\documentclass[12pt,a4paper,english,superscriptaddress,aps,nofootinbib]{revtex4}

\usepackage[utf8]{inputenc}
\usepackage[T1]{fontenc}
\usepackage{amsmath,amssymb,graphicx}
\makeatletter
\usepackage{babel}
\usepackage[active]{srcltx}
\usepackage{graphicx,color}
\usepackage{subfigure}
\usepackage{changebar}
\usepackage{upgreek}
\usepackage{hyperref}
\hypersetup{colorlinks=true,urlcolor= blue,citecolor=blue,linkcolor= blue}
\usepackage{braket}
\usepackage{dsfont}
\usepackage{mathtools}
\usepackage{slashed}
\usepackage{empheq}
\usepackage{tikz}
\usepackage{tikz-feynman}
\usepackage{multirow}
\usetikzlibrary{decorations.pathmorphing}

\usepackage{graphicx}
\usepackage{amsfonts}
\usepackage{amsmath}
\newcommand{\E}{\mathcal E}
\newcommand{\dd}{\mathrm d}
\newcommand{\tr}{\operatorname{Tr}}

\newcommand{\rnE}{\mathcal E}
\newcommand{\rnR}{\mathcal R}

\newcommand{\rnd}{\mathrm d}
\newcommand{\rnB}{B_{\mathrm{ext}}}
\newcommand{\rnint}{\int_h^\infty\! \rnd x\,}

\begin{document}

\title{Charge response of chiral solitons outside a Reissner-Nordstr\"om black hole}

\author{F. C. E. Lima}
\email{cleiton.estevao@fisica.ufc.br}
\affiliation{Centro de Matématica, Computação e Cognição (CMCC), Universidade Federal do ABC (UFABC), Av. dos Estados 5001, 09210-580, Santo André, São Paulo, Brazil.}

\author{F. M. Belchior}
\email{belchior@fisica.ufc.br}
\affiliation{Departamento de Física, Centro de Ciências Exatas e da Natureza (CCEN), Universidade Federal da Paraíba (UFPB), 58051-970, João Pessoa, Paraíba, Brazil.}

\begin{abstract}
We investigate the influence of black-hole charge on electrically neutral chiral solitons in a Reissner–Nordstr\"om spacetime in the probe approximation. At constant horizon area, we demonstrate analytically that the exterior Killing energy decreases monotonically with increasing charge magnitude along smooth families of nonconstant stationary profiles. In the family studied numerically, energy and winding concentrate at smaller areal radii as the exterior baryon number increases. Near extremality, smooth matching to the extremal profile gives a deficit from unity proportional to the cube of the Hawking temperature.

\end{abstract}

\maketitle

%%%%%%%%%%%%%%%%%%%%%%%%%%%%%%%%%%%%%%%%%%%%%%%%%%%%%%%%%%%%%%%%%%%%%%%%%%%%%%%%%%%%%%%%%%%%%%%%%%%%%%%%%%%%%%%%%%%%%%%%%%%%%%%%%%%%%%%%%%%%%%%%

\newpage

\section{Introduction}

Topological solitons offer an interesting perspective on the relationship between nonlinear field theories and gravitation. A prominent example is provided by the Skyrme model, originally developed to describe baryons as topologically nontrivial configurations of a nonlinear chiral field \cite{SkyrmeB,Manton2022Nuclei,manton2024}. In this model, the interplay between the quadratic and quartic derivative terms allows the formation of spatially localised, finite-energy configurations whose winding number is identified with the baryon number \cite{manton2024}. Although these properties are well understood in flat spacetime, the presence of a gravitational field introduces new features into the problem \cite{Ipinza2021gravitating,vera2025,Dzhunushaliev2025}. Spacetime curvature modifies the balance between the different contributions to the soliton energy and can substantially influence its spatial structure and stability \cite{PS,GN}.

In the vicinity of a black hole, the situation becomes particularly interesting because the event horizon changes the boundary conditions imposed on the chiral field \cite{khodaei2019,Shnir2020}. Unlike regular configurations in flat spacetime, for which the winding number takes integer values, a chiral soliton surrounding a black hole may carry a fractional exterior baryon number \cite{MSW,HPRS,Shnir2020}. Since the pioneering work of Luckock and Moss \cite{LM}, the existence of Skyrmion hair has motivated several investigations into the interaction between topological matter and black-hole geometries \cite{HPRS,Shnir2020}. These studies have broadened our understanding of the conditions under which nonlinear matter can persist outside an event horizon. Nevertheless, understanding how the physical parameters of a black hole affect the energy, spatial distribution, and topological properties of such configurations remains an interesting question.

Within this framework, the Reissner-Nordstr\"{o}m geometry \cite{Reissner1916,Nordstrom1918} offers a natural setting for exploring the influence of electric charge on chiral solitons. When the chiral field is electrically neutral, its interaction with the black hole occurs entirely through the background geometry, making it possible to distinguish gravitational effects from direct electromagnetic interactions \cite{HPRS,Kirichenkov2024}. Furthermore, varying the electric charge while preserving the horizon area allows the soliton configurations to be compared over the same radial domain. Of particular interest is the approach to extremality, where the surface gravity and Hawking temperature vanish as the inner and outer horizons coincide \cite{Hawking1975,Bardeen1973,Gibbons1977,Wald2001}. The accompanying development of an increasingly extended near-horizon throat \cite{CarrollJohnsonRandall} raises the question of how chiral configurations respond to this geometric transition and whether integer exterior winding can be recovered in the extremal limit.

The present work is motivated by the desire to understand the physical mechanisms through which black-hole charge influences electrically neutral chiral solitons. To accomplish our purpose, we consider the massless two-flavour Skyrme model in a Reissner–Nordström spacetime, neglecting the gravitational back-reaction effect of the chiral field. Rather than relying exclusively on numerical solutions, we develop a variational approach that establishes the monotonic decrease of the exterior Killing energy with increasing charge and connects its curvature to the second variation of the energy functional. This analysis is complemented by an investigation of radial stability and the changes in the spatial distribution of energy and baryon number. Particular attention is devoted to the near-extremal regime, where matching to a smooth extremal configuration reveals that the exterior winding approaches unity, with its deficit vanishing as the cube of the Hawking temperature. 

We organize our article as follows. In Sec. \ref{s2}, we introduce the geometric and dynamical framework, derive the exterior Killing energy and radial field equation, and establish the boundary conditions governing regular chiral configurations. In Sec. \ref{s3}, we examine the response of chiral solitons to variations in the black-hole charge. In Sec. \ref{s4} addresses the extremal limit and establishes the scaling behaviour of the exterior winding deficit through a near-horizon matching analysis. Finally, Sec. \ref{s5} our findings are announced.

\section{Neutral hedgehog in a charged geometry}\label{s2}

To investigate the influence of black-hole charge on the structure and energy of chiral solitons, we consider the massless two-flavour Skyrme model in a fixed Reissner-Nordstr\"om spacetime. Within this framework, the chiral field does not couple directly to the electromagnetic field. Thus, the electric charge affects its dynamics exclusively through the background geometry. Meanwhile, spherical symmetry allows us to adopt the hedgehog ansatz and reduce the field equations to a radial problem. Unlike in flat spacetime, the event horizon introduces an inner boundary at which regularity replaces the usual condition at the spatial origin. In this section, we introduce the geometric and dynamical framework, derive the radial energy functional from the Skyrme action, and obtain the corresponding field equation. Posteriorly, we examine the near-horizon and asymptotic behaviour of the chiral field to establish the appropriate boundary conditions. Naturally, this formulation provides the basis for investigating how variations in the black-hole charge affect the soliton energy, radial stability, and exterior baryon number.

\subsection{Reissner-Nordstr\"om geometry and chiral field dynamics}\label{2.1}

We consider a four-dimensional, asymptotically flat, electrically charged black hole described by the Reissner-Nordström solution of the Einstein-Maxwell equations \cite{Reissner1916,Nordstrom1918}. This geometry provides a natural setup for investigating the influence of electric charge on chiral solitons while preserving the spherical symmetry of the Schwarzschild background, on which Skyrmion configurations have previously been constructed \cite{LM,HPRS}. Throughout this work, we will adopt the probe approximation, neglecting the gravitational back-reaction of the chiral field. Rather than parametrising the geometry directly in terms of the black-hole mass and electric charge, we express it in terms of the outer and inner horizon radii, denoted by $r_+$ and $r_-$, respectively. Particularly, this parametrisation is convenient for investigating charge-induced geometric deformations at fixed horizon area, once it preserves the radial domain of the chiral field as the electric charge varies. In standard spherical coordinates $(t,r,\theta,\phi)$, $r$ is the radius and the exterior line element is\footnote{Throughout this work, we adopt natural units $\hbar=c=k_{\mathrm B}=1$ and the metric signature $(-,+,+,+)$. The black-hole mass $M$ and electric charge $Q$ are expressed in geometrised units.}
\begin{align}
     ds^2=-N\, dt^2+\frac{dr^2}{N}+r^2\,d\Omega_2^2 \qquad \mathrm{with} \qquad N=\left(1-\frac{r_+}{r}\right)\left(1-\frac{r_-}{r}\right).
 \label{Eq1}
\end{align}
The Killing vector $\partial_t$ has unit norm in magnitude at infinity\footnote{The vector field $\xi=\partial_t$ is the Killing vector associated with the time-translation symmetry of the static spacetime, satisfying the Killing equation $\nabla_\mu\xi_\nu+ \nabla_\nu\xi_\mu=0$. It is timelike outside the event horizon, becomes null at the horizon, and is normalized such that $\xi^\mu\xi_\mu\to-1$ at spatial infinity.} \cite{elgood2020}. By expanding $N=1-2M/r+Q^2/r^2$ one obtains $2M=r_++r_-$ and $Q^2=r_+r_-$. Furthermore, let us define $q=Q^2/r_+^2=r_-/r_+$. For the family of configurations with constant horizon area and $0\leq q<1$, the mass parameter and surface gravity are
\begin{align}
    M=\frac{r_+}{2}(1+q) \qquad \mathrm{and} \qquad  \kappa=\frac12\left.\frac{\dd N}{\dd r}\right|_{r_+}=\frac{1-q}{2r_+}.
 \label{Eq2}
\end{align}
The associated Hawking temperature is $T_H=\kappa/(2\pi)$ \cite{Hawking1975,Bardeen1973, Gibbons1977,Wald2001}. As follows from Eq. \eqref{Eq2}, increasing the electric charge while maintaining a constant horizon area, $4\pi r_+^2$, increases the black-hole mass $M$ and simultaneously reduces both the surface gravity and the Hawking temperature. In the limit, $q\to1$, the inner and outer horizons coincide, and both $\kappa$ and $T_H$ vanish.

To describe the dynamics of the neutral chiral field on the Reissner–Nordström background, we adopt the massless two-flavour Skyrme model, see Refs. \cite{vera2025,manton2024,HenriquezBaez2025}. In this case, the corresponding matter action comprises the conventional nonlinear sigma-model term, quadratic in the derivatives of the chiral field, and the quartic Skyrme term, which is responsible for stabilizing solitonic configurations against spatial rescaling in flat spacetime. Therefore, in the absence of an electromagnetic coupling, the matter action is
\begin{align}
    S=\int \dd^4x\,\sqrt{-g}\left[\frac{f^2}{4}\tr(L_\mu L^\mu)+\frac{1}{32e^2}\tr([L_\mu,L_\nu][L^\mu,L^\nu])\right] \qquad \mathrm{with} \qquad L_\mu=U^\dagger\partial_\mu U.
    \label{Eq3}
\end{align}
Here, $L_\mu$ denotes the left-invariant chiral current\footnote{The chiral current $L_\mu=U^\dagger\partial_\mu U$ takes values in the Lie algebra $\mathrm{SU}(2)$ of traceless anti-Hermitian $2\times 2$ matrices, satisfying $L_\mu^\dagger=-L_\mu$ and $\mathrm{Tr}(L_\mu)=0$.} or the Maurer–Cartan form associated with the chiral fields $U\in SU(2)$ \cite{speight2008}. Furthermore, $f$ has mass dimension one and $e$ is dimensionless. Naturally, within this framework, the Maxwell potential is absent from $L_\mu$. Besides, we impose the hedgehog ansatz $U=\cos\,F+i\,\boldsymbol{\tau}\cdot\boldsymbol n\,\sin F$, where $\boldsymbol n=\hat{\boldsymbol r}$ and $\tr(\tau_a\tau_b)=2\delta_{ab}$. Within the present formulation, the Reissner–Nordstr\"om metric function $(N)$, its derivative with respect to the charge parameter $(N_q)$, and its relative response to variations in the electric charge $(N_q/N)$ are given, respectively, by
\begin{align}
    N(x,q)=\frac{z(z+\Delta)}{x^2},\qquad N_q=\left.\partial_q N\right|_{x,h}=-\frac{hz}{x^2},\qquad \mathrm{and} \qquad \frac{N_q}{N}=-\frac{h}{x-qh}.
    \label{Eq4}
\end{align}
Here, one defines $x=efr$, $h=efr_+$, $z=x-h$ and $\Delta=h(1-q)$. Besides, the prime notation is the derivative with respect to $x$. It is essential to highlight that the negativity of $N_q$ throughout the black-hole exterior implies that increasing the electric charge while preserving the horizon area reduces the lapse function $\sqrt{N}$.

Finally, we emphasize that the parameters $e$, $f$, and $h$ remain constant throughout the charge variation. Within the probe approximation, the background metric is regarded as a prescribed geometry, and the gravitational back-reaction effect of the chiral field is neglected\footnote{The probe approximation corresponds to the regime in which the gravitational contribution of the chiral field is sufficiently weak to be neglected \cite{Shnir2020}. Thus, in the complete Einstein–Maxwell–Skyrme theory, the gravitational field equations read $G_{\mu\nu}=8\pi G_{\mathrm N}(T_{\mu\nu}^{\mathrm{EM}}+T_{\mu\nu}^{\mathrm{Skyrme}})$, where $G_{\mathrm N}$ is Newton's gravitational constant \cite{Kirichenkov2024,HenriquezBaez2025}. Upon introducing the characteristic length scale $(ef)^{-1}$, the gravitational coupling of the chiral sector is governed by the dimensionless combination $8\pi G_{\mathrm N}f^{2}$. Consequently, in the weak gravitational coupling regime, $8\pi G_{\mathrm N}f^{2}\ll1$, the metric deformation induced by the chiral energy-momentum tensor can be neglected at dominant order, provided that the dimensionless matter sources remain bounded and do not invalidate the perturbative expansion \cite{Kirichenkov2024,Dzhunushaliev2025}. Physically, this approximation preserves the influence of the background curvature on the chiral dynamics while disregarding the reciprocal gravitational influence of the chiral configuration on the background geometry.}. Accordingly, both the static radial profile $F=F(x)$, which characterizes the spatial structure of the chiral soliton, and its fluctuations are determined on the prescribed Reissner-Nordstr\"om spacetime. This formulation provides the basis for the subsequent analysis of the soliton energy and radial stability.

\subsection{On the Killing energy of chiral solitons}

Having established the geometric background and the chiral field dynamics, we now derive the Killing energy associated with static hedgehog configurations outside the event horizon. This requires evaluating the quadratic and quartic invariants of the chiral current entering the matter action \eqref{Eq3}. To accomplish our purpose, it is convenient to express the Maurer–Cartan one-form $L=L_\mu\mathrm{d}x^\mu$ (with $L_\mu=U^\dagger\partial_\mu U$) in terms of the radial chiral profile and the angular dependence of the hedgehog ansatz \cite{Canfora2013}. Such a decomposition allows us to distinguish the radial and angular contributions to the energy and identify how the background geometry enters the corresponding energy functional.

For convenience, let us introduce $s=\sin F$ and $c=\cos F$. Substituting the hedgehog ansatz into the Maurer-Cartan form $L=U^\dagger dU$ and employing the Pauli matrix identity $(\boldsymbol{\tau}\cdot\mathbf{u})(\boldsymbol{\tau}\cdot\mathbf{v})=(\mathbf{u}\cdot\mathbf{v})\mathbb{I}_2
+i\boldsymbol{\tau}\cdot(\mathbf{u}\times\mathbf{v})$, we find that the terms proportional to the identity matrix vanish by virtue of the relations $c\,dc+s\,ds=0$ and $\mathbf{n}\cdot d\mathbf{n}=0$. Therefore, the resulting Maurer-Cartan form is traceless and anti-Hermitian and takes values in the Lie algebra $\mathrm{SU}(2)$. Accordingly, writing $L=i\boldsymbol{\tau}\cdot\boldsymbol{\ell}$, with $\boldsymbol{\ell}\in\Omega^1(\mathcal M,\mathbb R^3)$ the three-component one-form in the internal space boils down to
\begin{align}
    \boldsymbol\ell=\boldsymbol n\,\dd F+sc\,\dd\boldsymbol{n}+s^2\,\boldsymbol{n}\times\dd\boldsymbol{n}.
    \label{Eq5}
\end{align}
For static hedgehog configurations, the radial and angular dependences of the chiral field are entirely encoded in $F$ and $\mathbf{n}$, respectively\footnote{Here, $F=F(r)$ is the real, dimensionless radial chiral profile function, whereas $\mathbf n=\hat{\mathbf r}$ is the unit vector in the internal isospin space, identified with the spatial radial direction through the hedgehog ansatz.}. Therefore, the first term in Eq. \eqref{Eq5} accounts exclusively for the radial variation of the chiral profile, whereas the remaining terms describe its angular structure. Using the differential of the radial unit vector in spherical coordinates, $\mathrm{d}\mathbf{n}=\mathbf{e}_{\theta}\mathrm{d}\theta+\mathbf{e}_{\phi}\sin\theta\,\mathrm{d}\phi$, one obtains the spatial components of $\boldsymbol{\ell}$, i.e., 
\begin{align}
    \boldsymbol\ell_r=F_r\boldsymbol n, \qquad \boldsymbol\ell_\theta=sc\,\boldsymbol e_\theta+s^2\boldsymbol e_\phi \qquad \mathrm{and}\qquad \boldsymbol\ell_\phi=\sin\theta\,(sc\,\boldsymbol e_\phi-s^2\boldsymbol e_\theta),
    \label{Eq6}
\end{align}
where $F_r=\dd F/\dd r$.

To simplify the evaluation of the quadratic and quartic invariants entering the matter action \eqref{Eq3}, we express the spatial components of the chiral current in a local orthonormal frame associated with the metric \eqref{Eq1}. This amounts to rescaling the radial and angular components in Eq. \eqref{Eq6} by the factors $\sqrt{N}$, $1/r$, and $1/(r\sin\theta)$, respectively. Therefore, the resulting components are mutually orthogonal in the internal isospin space, with squared norms $a=NF_r^2$ along the radial direction and $b=s^2/r^2$ along each angular direction. This decomposition makes explicit the metric dependence of the radial gradients, whereas the angular contributions are determined by the spherical geometry and the chiral profile. Furthermore, using the Pauli matrix algebra, we have $\mathrm{Tr}(L_iL_j)=-2\boldsymbol{\ell}_i\cdot\boldsymbol{\ell}_j$ and $[L_i,L_j]=-2i\boldsymbol{\tau}\cdot(\boldsymbol{\ell}_i\times\boldsymbol{\ell}_j)$. Consequently, taking into account the static condition $L_t=0$ and the orthogonality of the spatial components, one concludes that
\begin{align}
    \tr(L_\mu L^\mu)=-2(a+2b) \qquad \mathrm{and} \qquad \tr([L_\mu,L_\nu][L^\mu,L^\nu])=-16(2ab+b^2).
    \label{Eq7}
\end{align}
In the quartic term, the trace of a squared commutator contributes $-8|\boldsymbol\ell_i\times\boldsymbol\ell_j|^2$. The sum includes both orderings of each pair, so the contribution of the radial-angular pairs is $2ab$ and the purely angular pair provides $b^2$ inside the parentheses.

Having obtained the quadratic and quartic invariants of the chiral current, let us determine the energy associated with the time-translation symmetry of the background geometry. To accomplish our purpose, we 
analyze the energy-momentum tensor of the chiral field, which follows from the variation of the matter action \eqref{Eq3} with respect to the inverse metric, namely,
\begin{align}
    T_{\mu\nu}=-\frac{2}{\sqrt{-g}}\frac{\delta S}{\delta g^{\mu\nu}}.
    \label{Eq8}
\end{align}
The static matter Lagrangian density is\footnote{One defines the matter Lagrangian adopting the Eqs. \eqref{Eq3} and \eqref{Eq7}.}
\begin{align}
    \mathcal L=-\frac{f^2}{2}\left(NF_r^2+\frac{2\sin^2 F}{r^2}\right)-\frac{1}{2e^2}\left( \frac{2N\sin^2 F\,F_r^2}{r^2}+\frac{\sin^4 F}{r^4}\right).
    \label{Eq9}
\end{align}

For static hedgehog configurations, the chiral field satisfies $\partial_t U=0$, implying $L_t=0$. Consequently, all contractions of the chiral current involve only spatial components of the inverse metric, such that $\partial\mathcal{L}/\partial g^{tt}=0$. Recalling that $g_{tt}=-N$, the temporal component of the energy-momentum tensor reduces to
\begin{align}
    T_{tt}=g_{tt}\mathcal{L}=-N\mathcal{L}.
    \label{Eq10}
\end{align}
Since the Reissner-Nordstr\"om geometry admits a timelike Killing vector $\xi^\mu=(\partial_t)^\mu$ throughout the exterior region, the corresponding Killing energy of the chiral configuration becomes
\begin{align}
    E=\int_{\Sigma_t}\dd^3x\,\sqrt{\gamma}\, T_{\mu\nu}n^\mu\xi^\nu,
    \label{Eq11}
\end{align}
where $\Sigma_t$ is a constant-time spatial hypersurface restricted to the black-hole exterior, $n^\mu$ is its future-directed unit normal, and $\gamma$ is the determinant of the induced spatial metric. From the line element \eqref{Eq1}, the induced metric reads $\gamma_{ij}=\operatorname{diag}\left(N^{-1},r^2,r^2\sin^2\theta\right)$. Accordingly, the normalization condition $g_{\mu\nu}n^\mu n^\nu=-1$ and the determinant of the induced spatial metric yield, respectively, $n^\mu=\frac{1}{\sqrt{N}}\delta^\mu_t$ and $\sqrt{\gamma}=\frac{r^2\sin\theta}{\sqrt{N}}$.
Therefore, the local energy density measured by a static observer is $\rho=T_{\mu\nu}n^\mu n^\nu=\frac{T_{tt}}{N}=-\mathcal{L}$. It is worth emphasizing that the Killing energy differs from the integral of the local energy density over the proper spatial volume by the gravitational redshift factor $\sqrt{N}$, since $\xi^\mu=\sqrt{N}\,n^\mu$. Thus, substituting the above expressions into the definition of the Killing energy, one obtains
\begin{align}
    \mathrm E&=-\int_{r_+}^{\infty}\dd r \int_0^\pi\dd\theta\int_0^{2\pi}\dd\phi\, r^2\sin\theta\,\mathcal{L}.
    \label{Eq12}
\end{align}
Therefore, by substituting the invariants \eqref{Eq7} into the matter Lagrangian density defined in Eq. \eqref{Eq3}, one finds
\begin{align}
    \mathcal{L}&=-\frac{f^2}{2}(a+2b)
    -\frac{1}{2e^2}(2ab+b^2)
    \label{Eq13}
\end{align}
i.e.
\begin{align}
    \mathcal L=-\frac{f^2}{2}\left(
    NF_r^2+\frac{2s^2}{r^2}\right)
    -\frac{1}{2e^2}\left(
    \frac{2Ns^2F_r^2}{r^2}
    +\frac{s^4}{r^4}\right).
    \label{Eq14}
\end{align}
Owing to the spherical symmetry of the resulting energy density, the angular integration can be performed explicitly. Consequently, the Killing energy of the static chiral configuration outside the event horizon takes the form
\begin{align}
    E=4\pi\int_{r_+}^{\infty}\dd r\,
    \left[\frac{f^2}{2}\left(r^2NF_r^2+2s^2\right)
    +\frac{1}{2e^2}\left(2Ns^2F_r^2+\frac{s^4}{r^2}\right)\right].
    \label{Eq15}
\end{align}
It is important to note that the cancellation of the metric factors arising from the spatial volume element and the temporal projection does not eliminate the influence of the background geometry on the soliton energy. Indeed, as evidenced by Eq. \eqref{Eq14}, the metric function $N$ explicitly enters all contributions involving radial derivatives of the chiral profile through the inverse metric component $g^{rr}=N$. In contrast, the purely angular contributions exhibit no explicit dependence on $N$. This distinction will play a central role in the subsequent investigation of the energy response of chiral solitons to variations in the black-hole charge at fixed horizon area.

To facilitate the subsequent investigations, it is convenient to express the Killing energy in terms of the dimensionless radial coordinate introduced in Sec. \ref{2.1}. The characteristic length scale of the chiral sector is $(ef)^{-1}$, whereas the corresponding energy scale is $4\pi f/e$. Therefore, recalling that $x=efr$ and employing the relations $F_r=efF'$ and $\dd r=\dd x/(ef)$, the Killing energy boils down to
\begin{align}
    E=\frac{4\pi f}{e}\,\E[F;q],
    \label{Eq16}
\end{align}
where $\E[F;q]$ is the dimensionless Killing energy functional, defined by
\begin{align}
    \E[F;q]=\int_h^\infty\dd x\,K.
    \label{Eq17}
\end{align}
Here, $h=efr_+$ represents the dimensionless radius of the event horizon, and $K$ is the radial density of the dimensionless Killing energy per unit coordinate $x$, i.e.,
\begin{align}
    K=\frac{1}{2}N(x,q)A(x,F)F'^2+V(x,F),
    \label{Eq18}
\end{align}
where we define the auxiliary function as
\begin{align}
    A(x,F)=x^2+2\sin^2F.
    \label{Eq19}
\end{align}
This function determines, together with the metric function $N(x,q)$, the coefficient of the radial-gradient contribution to the energy density, incorporating contributions from both the nonlinear sigma-model and the quartic Skyrme interaction. Meanwhile, the function
\begin{align}
    V(x,F)=\sin^2F+\frac{\sin^4F}{2x^2}
    \label{Eq20}
\end{align}
collects the purely angular contributions arising from the nontrivial angular dependence of the hedgehog configuration. Although the original four-dimensional Skyrme model contains no explicit potential term, the spherical reduction of the theory naturally gives rise to an effective radial potential $V(x,F)$.

\subsection{Radial equation: near-horizon and asymptotic behaviour}\label{sec:ends}

Having established the dimensionless Killing energy functional \eqref{Eq16}, let us derive the radial field equation governing static chiral configurations outside the event horizon. To accomplish our purpose, we consider an infinitesimal deformation of the chiral profile, i.e., $F(x)\rightarrow F(x)+\lambda\eta(x)$ being $\lambda$ a real infinitesimal parameter and $\eta(x)$ a regular radial variation that preserves the asymptotic vacuum condition. Throughout the variational procedure, the background geometry is kept unaltered, so that both the charge parameter $q$ and the dimensionless horizon radius $h$ remain unchanged. Accordingly, the metric function $N(x,q)$ does not vary with the chiral field. Taking the first variation of the energy functional \eqref{Eq17} with the radial energy density given by \eqref{Eq18}, and integrating by parts the term involving the derivative of $\eta(x)$, one arrives at
\begin{align}
    \delta_F\E[\eta]=[NAF'\eta]_h^\infty+\int_h^\infty\dd x\left[\tfrac12 NA_FF'^2+V_F-(NAF')'\right]\eta,
    \label{Eq21}
\end{align}
where $A_F=\frac{\partial A}{\partial F}$. The momentum $NAF'$ vanishes at a regular horizon. Consequently, the boundary contribution at the event horizon vanishes for any regular variation, without requiring the radial variation $\eta(h)$ to vanish. 

Within this framework, the Euler–Lagrange equation is
\begin{align}
    (NAF')'=\frac{1}{2}NA_F F'^2+V_F,
    \label{Eq22}
\end{align}
i.e., by adopting the Eq. \eqref{Eq18}, one obtains\footnote{At the event horizon, the vanishing of $N$ causes the coefficient of the highest-order derivative in Eq. \eqref{Eq22} to vanish. Therefore, the radial equation becomes degenerate at $x=h$, and its normal form, Eq. \eqref{Eq23a}, exhibits singular coefficients. Then, the regularity of the chiral field imposes a relation between its horizon value and its first radial derivative.}
\begin{align}
    F''=\frac{V_F}{NA}-\left(\frac{N_x}{N}+\frac{2x}{A}\right)F'-\frac{A_F}{2A}F'^2.
    \label{Eq23a}
\end{align}
Eqs. \eqref{Eq22} and \eqref{Eq23a} constitute a second-order nonlinear differential equation governing the spatial structure of the chiral field outside the event horizon. Its nonlinear character originates from both the nonlinear sigma-model and the quartic Skyrme interaction, whereas the influence of the background geometry is encoded in the metric function $N(x,q)$ and its radial derivative $N_x$. Although the chiral field does not couple directly to the electromagnetic sector, the electric charge of the black hole modifies the radial field equation through these geometric quantities, thereby influencing the spatial distribution of the chiral configuration. Furthermore, the vanishing of the metric function at the event horizon renders the coefficients of Eq. \eqref{Eq22} potentially singular, imposing a regularity condition on the radial profile. At spatial infinity, the asymptotic flatness of the Reissner–Nordstr\"{o}m spacetime allows the chiral field to approach the vacuum configuration. These considerations motivate a separate analysis of the near-horizon and asymptotic behaviour of the solutions, from which the appropriate boundary conditions for the subsequent numerical investigation can be established.

\begin{figure}[!ht]
    \centering
    \includegraphics[width=0.5\linewidth]{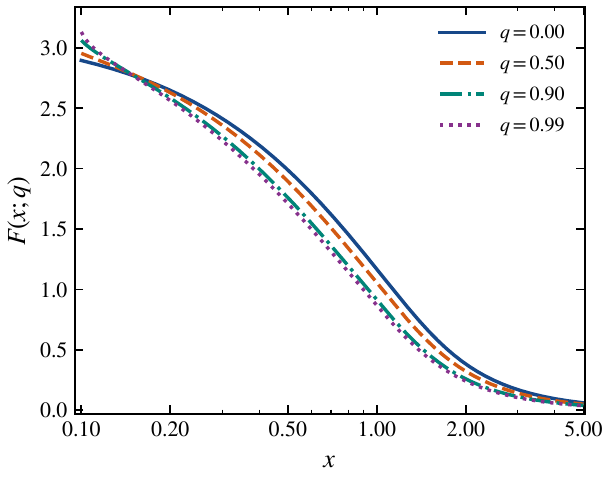}
    \caption{Chiral field profiles $F(x;q)$ outside the Reissner-Nordstr\"om event horizon for $h=0.10$ and $q=0.00$, $0.50$, $0.90$, and $0.99$.}
    \label{fig0}
\end{figure}

To illustrate the influence of the black-hole charge on the solutions of Eq. \eqref{Eq22}, Fig. \ref{fig0} displays the chiral field profiles for $h=0.10$ and four representative values of $q$. As the charge increases, the horizon value $F_h$ approaches $\pi$, whereas the amplitude of the chiral field decreases at intermediate radii. Despite these differences, all configurations remain positive and monotonically decreasing, approaching the vacuum at spatial infinity. This nonuniform response reflects the influence of the charged geometry on the spatial structure of the chiral soliton.

\subsubsection{On the near-horizon and asymptotic solutions}

To investigate the behaviour of the chiral field in the vicinity of the event horizon, we first examine the regularity of the background geometry in this region. As follows from Eq. \eqref{Eq1}, the radial component of the metric in static coordinates diverges at the event horizon owing to the vanishing of the metric function $N$. However, this divergence is a coordinate singularity rather than a physical singularity of the Reissner--Nordstr\"om spacetime. To formulate the regularity condition for the chiral field in a coordinate system that remains regular across the future event horizon, we introduce the advanced Eddington-Finkelstein coordinate $v=t+\int\frac{\mathrm{d}r}{N(r)}$, which implies that $\mathrm{d}t=\mathrm{d}v-\frac{\mathrm{d}r}{N(r)}$. Substituting this transformation into the line element \eqref{Eq1}, we obtain
\begin{align}
    \mathrm{d}s^2&=-N(r)\left(\mathrm{d}v-\frac{\mathrm{d}r}{N(r)}\right)^2+\frac{\mathrm{d}r^2}{N(r)}+r^2\mathrm{d}\Omega_2^2
    \label{Eq23}
\end{align}
and
\begin{align}
    \mathrm{d}s^2=-N(r)\,\mathrm{d}v^2+2\,\mathrm{d}v\,\mathrm{d}r+r^2\mathrm{d}\Omega_2^2,
    \label{Eq24}
\end{align}
where $\mathrm{d}\Omega_2=\mathrm{d}\theta^2+\sin^2\theta\,\mathrm{d}\phi^2$. In this coordinate representation, the metric remains regular and nondegenerate at the future event horizon. Thereby, we can investigate the regularity of the chiral configuration independently of the coordinate singularity present in Eq. \eqref{Eq1}.

To characterise the local behaviour of the solutions of Eq. \eqref{Eq22}, we recall that $z=x-h$ measures the displacement in the dimensionless areal radius from the event horizon, such that the near-horizon region corresponds to $z\to0^{+}$. For a nonextremal Reissner-Nordstr\"om black hole, i.e., $0\leq q<1$, the metric function possesses a simple zero at $x=h$. Consequently, its near-horizon behaviour can be determined by expanding Eq. \eqref{Eq4} in powers of $z$, which leads us to
\begin{align}
    N(x,q)\simeq\frac{\Delta}{h^2}z+\left(\frac{1}{h^2}-\frac{2\Delta}{h^3}\right)z^2+\mathcal{O}(z^3).
    \label{Eq25}
\end{align}
Recalling that $\Delta=h(1-q)$, the coefficients of the metric expansion are identified as
\begin{align}
    n_1=\frac{1-q}{h}  \qquad\text{and} \qquad n_2=\frac{2q-1}{h^2}.
    \label{Eq26}
\end{align}
Meanwhile, requiring the chiral field to be smooth at the future event horizon implies that the radial profile and its derivatives remain finite there. Accordingly, the local behaviour of the chiral field can be described by a Taylor expansion about $x=h$. Within this framework, the near-horizon expansions of the metric function and the radial chiral profile are given, respectively, by
\begin{align}
    N\simeq n_1z+n_2z^2+\mathcal{O}(z^3) \qquad \mathrm{and} \qquad F\simeq F_h+p_hz+\frac{1}{2}b_hz^2+\mathcal{O}(z^3).
    \label{Eq27}
\end{align}
Here, $F_h=F(h)$ is the value of the chiral profile at the event horizon, $p_h=\partial F/\partial x\vert_{x=h}$ and $b_h=\partial^2F/\partial x^2\vert_{x=h}$. Unlike the coefficients of the metric expansion, which are entirely determined by the background geometry, the coefficients $p_h$ and $b_h$ must be determined from the radial field equation. To accomplish this, we substitute the expansions \eqref{Eq27} into Eq. \eqref{Eq22} and solve the resulting relations, which leads us to
\begin{align}
    p_h=\frac{V_{F,h}}{n_1 A_h},
    \label{Eq28}
\end{align}
and
\begin{align}
    b_h=\frac{V_{Fx,h}+(V_{FF,h}-2n_2 A_h-4h n_1)p_h-\tfrac32 n_1 A_{F,h}p_h^2}{2n_1 A_h},
    \label{Eq29}
\end{align}
where
\begin{align}
    V_{Fx}=-\frac{2\sin(2F)\sin^2F}{x^3} \qquad \mathrm{and} \qquad V_{FF}=2\cos(2F)\left(1+\frac{\sin^2F}{x^2}\right)+\frac{\sin^2(2F)}{x^2}.
    \label{Eq30}
\end{align}

For $q<1$, the horizon value $F_h$ parametrizes the regular near-horizon expansion, with $p_h$ and $b_h$ given by Eqs. \eqref{Eq28} and \eqref{Eq29}. The admissible values of $F_h$ are selected by the vacuum condition, i.e., $F(x)\to 0$ when $x\to\infty$. To implement this condition at a finite outer radius, we linearize the radial equation \eqref{Eq22} about $F=0$ \footnote{At linear order, $A$ reduces to $x^2$, $V_F$ reduces to $2F$, and the term proportional to $A_F(F')^2$ vanishes.}, which yields 
\begin{align}
    \big[z(z+\Delta)F'\big]'=2F.
    \label{Eq31}
\end{align}

Introducing $y=1+2z/\Delta$ once $z=x-h$, one has
\begin{align}
    z(z+\Delta)=\frac{\Delta^2}{4}(y^2-1)  \qquad \mathrm{with} \qquad \frac{d}{dx}\equiv\frac{2}{\Delta}\frac{d}{dy}.
    \label{Eq32}
\end{align}
Upon substituting the Eq. \eqref{Eq32} into \eqref{Eq31} yields the Legendre equation of degree one, i.e., 
\begin{align}
    \frac{d}{dy}\left[(y^2-1)\frac{dF}{dy}\right]-2F=0.
    \label{Eq33}
\end{align}
Therefore, its solutions are
\begin{align}
    F^{(1)}(y)=y \qquad \mathrm{and} \qquad F^{(2)}(y)=\frac{y}{2}\log\frac{y+1}{y-1}-1.
    \label{Eq34}
\end{align}
Thus, the vacuum condition selects $Q_1(y)$, whose dominant term when $y\to\infty$ is $1/(3y^2)$. Since $y\sim 2x/\Delta$, the decaying solution of the linearized equation is
\begin{align}
    F(x)=\frac{12C}{\Delta^2}Q_1(y) \qquad \mathrm{with} \qquad C=\lim_{x\to\infty}x^2F(x).
    \label{Eq35}
\end{align}

By writing $y=2\xi/\Delta$ with $\xi=x-(1+q)h/2$, the logarithmic expansion of $Q_1$ yields
\begin{align}
    F(x)=\frac{3C}{\xi^2}\sum_{n=0}^{\infty}\frac{1}{2n+3}\left(\frac{\Delta}{2\xi}\right)^{2n}.
    \label{Eq36}
\end{align}
Meanwhile, in the extremal limit, $\Delta\to0$ and $\xi\to x-h$. Then, the $n=0$ term gives the decaying linear solution $F=C/(x-h)^2$ for $x>h$. For large $x$, the same term gives $C/\xi^2$, while the terms with $n\geq 1$ contribute at order $x^{-4}$ and higher. Finally, expanding $C/\xi^2$, one obtains
\begin{align}
    F\simeq \frac{C}{x^2}\left[1+\frac{(1+q)h}{x}+\mathcal{O}(x^{-2})\right].
    \label{Eq37}
\end{align}

Furthermore, at a finite outer radius $R$, Eq. \eqref{Eq35} gives the boundary condition
\begin{align}
    F'(R)=\frac{2}{\Delta}\frac{Q'_1(y_R)}{Q_1(y_R)}F(R) \qquad \mathrm{with} \qquad y_R=1+\frac{2(R-h)}{\Delta},
    \label{Eq38}
\end{align}
where $Q'_1=\mathrm{d}Q_1/\mathrm{d}y$. In this case, the amplitude $C$ cancels, so this condition can be used to select the horizon value $F_h$ on the desired branch. In the extremal case, the corresponding condition is $F'(R)=-2F(R)/(R-h)$. Multiplying Eq. \eqref{Eq31} by $F$ and integrating by parts gives the dimensionless energy beyond $R$ in the linear approximation, i.e., 
\begin{align}
    \mathcal{E}_{\mathrm{tail}}=-\frac{1}{2}(R-h)(R-h+\Delta)F(R)F'(R).
    \label{Eq39}
\end{align}
Thus, the dimensionless energy in the tail satisfies $\mathcal{E}_{\mathrm{tail}}\sim C^2/R^3$.

At extremality, $q=1$ and $N=z^2/(h+z)^2$, where $z=x-h$. The double zero of $N$ requires a separate analysis of the horizon condition. For a profile that is smooth in ingoing Eddington-Finkelstein coordinates, $NAF'=\mathcal{O}(z^2)$ and $(NAF')'=\mathcal{O}(z)$. Therefore, taking the horizon limit of the radial equation \eqref{Eq22} gives
\begin{align}
    V_F(h,F_h)=\sin(2F_h)\left(1+\frac{\sin^2 F_h}{h^2}\right)=0.
    \label{Eq40}
\end{align}
Consequently, the regularity condition restricts the horizon values of the chiral field to $F_h=k\pi/2$ with $k\in\mathbb{Z}$. For configurations with unit exterior baryon number and $F(\infty)=0$, we obtain $F_h=\pi$, as follows from the expression $B_{\mathrm{ext}}
=\frac{1}{\pi}\left(F_h-\frac{1}{2}\sin 2F_h\right)$.

To examine the transition from nonextremal to extremal configurations, consider family for which $F_h\to \pi$ as $q\to1^-$. Since $n_1=(1-q)/h$, a bounded horizon derivative in Eq. \eqref{Eq28} requires $V_{F,h}\mathcal O(1-q)$. Defining the signed deviation $w_h=F_h-\pi$, we expand both $V_{F,h}$ and $A_h$ around $F_h=\pi$. For $\vert w_h\vert\ll 1$, this yield
\begin{align}
    V_{F,h}=2w_h+\mathcal{O}(w_h^3) \qquad \text{and} \qquad A_h=h^2+2w_h^2+\mathcal{O}(w_h^4).
\end{align}
Substituting these expressions into Eq. \eqref{Eq28}, we find
\begin{align}
    (1-q)p_h=\frac{2w_h}{h}+\mathcal{O}(w_h^3).
    \label{e43}
\end{align}
Therefore, the linear coefficient in Eq. \eqref{e43} is nonzero for $h>0$. If $p_h$ has finite limit $p_*=\lim_{q\to1^-}p_h$, local inversion  gives
\begin{align}
    F_h\simeq \pi+\frac{hp_*}{2}(1-q)+o(1-q).
    \label{e44}
\end{align}
For monotonically decreasing configurations with $p_*<0$, this expression implies that $F_h$ approaches $\pi$ from below as the black hole approaches extremality.

At extremality, the double zero of the metric function $N$ modifies the regularity condition governing the near-horizon behaviour of the chiral field. Expanding the radial profile around $x=h$, one obtains
\begin{align}
    F(h+z)\simeq \pi+p_hz+\frac{1}{2}b_hz^2+\mathcal O(z^3).
\end{align}
Once $NA=z^2+\mathcal{O}(z^4)$ and $NA_FF'^2=\mathcal{O}(z^3)$, the two sides of Eq. \eqref{Eq22} become
\begin{align}
    (NAF')'=2p_hz+3b_hz^2+\mathcal{O}(z^3) \qquad \mathrm{and} \qquad \frac{1}{2}NA_FF'^2+V_F=2p_hz+b_hz^2+\mathcal{O}(z^3).
\end{align}
Equating the coefficients of $z^2$ yields $b_h=0$. Therefore, the regular near-horizon expansion of the extremal configuration takes the form
\begin{align}
    F(h+z)=\pi+p_hz+\mathcal{O}(z^3)
\qquad \text{and} \qquad
F'(h+z)=p_h+\mathcal{O}(z^2).
\end{align}
At the extremal horizon, regularity constrains the value of the chiral field while leaving its first radial derivative undetermined by the local expansion. The admissible values of $p_h$ are subsequently determined by imposing the asymptotic vacuum condition $F(\infty)=0$. For the numerical integration, the near-horizon expansion provides the initial conditions at $x=h+\epsilon$, with $\epsilon>0$ sufficiently small, whereas the asymptotic solution imposes $F'(R)=-2F(R)/(R-h)$ at a sufficiently large radius $R$. The existence of a globally regular extremal solution thus depends on the compatibility of these boundary conditions.

\section{Charge response and radial stability of chiral solitons}
\label{s3}

The electric charge of the black hole influences the energetic and topological properties of chiral solitons through its contribution to the background geometry. To quantify this effect, the charge parameter is varied while keeping the horizon area and the Skyrme model parameters unchanged. Here, let us examine how the exterior Killing energy varies with the black-hole charge and relate its curvature along stationary branches to the second variation of the energy functional. This variational framework also provides the basis for investigating the linear stability of the stationary configurations against radial perturbations on the fixed background.

\subsection{Energy response and black-hole charge}
\label{s3.1}

Let $F(x;q)$ be a smooth one-parameter family of stationary solutions parametrised by $q=Q^2/r_+^2$, with $0\leq q<1$. Throughout this analysis, the horizon radius $r_+$ and the Skyrme model parameters $e$ and $f$ are kept constant. Consequently, the dimensionless horizon radius $h=efr_+$ is independent of $q$, and the radial integration domain remains unchanged. Therefore, by evaluating the energy functional \eqref{Eq17} on these solutions yields
\begin{align}
    \begin{aligned}
    \frac{\rnd\rnE}{\rnd q}&=\rnint\left[\tfrac12 N_q A F'^2+\big(\tfrac12 N A_F F'^2+V_F\big)u+NAF'u'\right]\\
    &= [NAF'u]_h^\infty+\rnint\left[\tfrac12 N_q A F'^2+\big(\tfrac12 N A_F F'^2+V_F-(NAF')'\big)u\right].
    \end{aligned}
    \label{Eq42}
\end{align}
Here, $u(x;q)\equiv(\partial F/\partial q)_{x,h}$ is the linear response of the stationary chiral profile to variations in the charge parameter $q$ and $u'=\partial u/\partial x$, Furthermore, the coefficient of $u$ in the last integral vanishes by Eq. \eqref{Eq22}. At a regular horizon, $N\simeq n_1z+\mathcal O(z^2)$, $F'\simeq p_h+\mathcal O(z)$ and $u\simeq u_h+\mathcal O(z)$, so $NAF'u=\mathcal O(z)$ even for $u_h\neq0$. At infinity, Eq. \eqref{Eq38} gives $F'\simeq -2C/x^3+\mathcal O(x^{-4})$ and $u\simeq (\rnd C/\rnd q)/x^2+\mathcal O(x^{-3})$. Therefore, the other boundary term is $\mathcal O(x^{-3})$.

Consequently, the energy variation is entirely governed by the explicit dependence of the metric function on the charge parameter. Using the expression for $N_q$ given in Eq. \eqref{Eq4}, we find
\begin{align}
    \frac{\rnd\rnE}{\rnd q}=-\int_{h}^{\infty}\,\left[\frac{h(x-h)}{2x^2}\big(x^2+2\sin^2 F\big)F'^2\right].
    \label{Eq44}
\end{align}
For $x>h>00$, the weight $h(x-h)A/(2x^2)$ in Eq. \eqref{Eq44} is strictly positive. Thus, $\rnd\rnE/\rnd q<0$ along any differentiable family of nonconstant stationary profiles. Hence, increasing the magnitude of the black-hole charge while preserving the horizon area necessarily reduces the exterior Killing energy. This result follows solely from the stationarity of the energy functional and remains valid even for stationary configurations that are saddle points rather than local minima of the energy.

Meanwhile, the radial contribution $K_r=NAF'^2/2$ obeys
\begin{align}
    \rnR=-\left.\partial_q K_r\right|_F=-\frac{N_q}{N}K_r=\frac{h}{x-qh}K_r.
    \label{Eq45}
\end{align}
Naturally, the fractional reduction per unit $q$, $\mathcal R/K_r$, approaches $1/(1-q)$ as $x\to h^+$ wherever $K_r\neq 0$. In this case, the absolute response vanishes there. Indeed, $h(x-h)/(2x^2)=z/(2h)+\mathcal O(z^2)$ near $h$, while $A=x^2+\mathcal O(x^{-4})$ in the far field. Thus,
\begin{align}
    \mathcal R(h+z;q)\simeq \frac{A_h p_h^2}{2h}z+\mathcal O(z^2) \qquad \mathrm{and} \qquad \mathcal R(x;q)=\frac{2hC^2}{x^5}+\mathcal O(x^{-6}).
    \label{Eq46}
\end{align}
The asymptotic behavior of $\mathcal{R}$ in Eq. \eqref{Eq46} allows us to determine the contribution of each radial region to the total energy response. For a given $q<1$, by introducing $z=x-h$ and integrating over the near-horizon region, we obtain
\begin{align}
    \int_h^{h+\epsilon}\mathcal{R}(x;q)\,\mathrm{d}x&=\int_0^\epsilon\left[\frac{A_hp_h^2}{2h}z+\mathcal{O}(z^2)\right]\mathrm{d}z=\frac{A_hp_h^2}{4h}\epsilon^2+\mathcal{O}(\epsilon^3).
    \label{Eq47}
\end{align}
Similarly, in the asymptotic region, the radial contribution takes the form
\begin{align}
    \int_X^\infty\mathcal{R}(x;q)\,\mathrm{d}x&=\int_X^\infty\left[\frac{2hC^2}{x^5}+\mathcal{O}(x^{-6})\right]\mathrm{d}x=\frac{hC^2}{2X^4}+\mathcal{O}(X^{-5}).
    \label{Eq48}
\end{align}
These results establish the convergence of the radial integral at both endpoints. Thus, the near-horizon contribution vanishes quadratically as $\epsilon\to0$, whereas the asymptotic contribution decays as $X^{-4}$ when $X\to\infty$.

To examine how the energy response is distributed across different radial scales, we introduce the logarithmic radial coordinate $y=\ln x$. Since $\mathrm{d}x=x\,\mathrm{d}y$, the total energy response can be expressed as
\begin{align}
    -\frac{\mathrm{d}\mathcal{E}}{\mathrm{d}q}=\int_h^\infty\mathcal{R}(x;q)\,\mathrm{d}x=\int_{\ln h}^\infty e^y\mathcal{R}(e^y;q)\,\mathrm{d}y.
    \label{Eq49}
\end{align}
Hence, $x\mathcal{R}(x;q)$ is the contribution to the total energy response per logarithmic interval in radius.

For a finite shell, the integration by parts in \eqref{Eq42} leaves a term at each cut. Defining the energy up to radius $x$ by $\mathcal E_{<}(x;q)=\int_h^x K(s;q)\,\rnd s$, we obtain along the branch
\begin{align}
    \frac{\mathrm d K}{\mathrm d q}=-\rnR+(NAF'u)' \qquad \mathrm{and} \qquad \frac{\mathrm d\mathcal E_{<}(x;q)}{\mathrm dq}=-\int_h^x \rnR(s;q)\,\rnd s+NAF'u\big|_x .
    \label{Eq50}
\end{align}
Note that the first term measures the change in the cost of radial gradients keeping the fixed field. The second measures the energy redistribution as the field adjusts. It enters the complementary interval with the opposite sign. Consequently a shell can gain energy even when the total energy decreases.

\begin{figure}[!ht]
    \centering
    \includegraphics[width=0.5\linewidth]{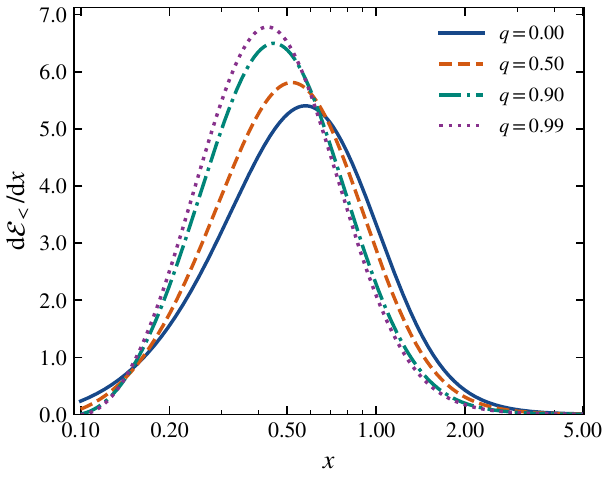}
    \caption{Radial distribution of the dimensionless Killing energy, $\mathrm d\mathcal E_{<}/\mathrm dx$ for $h=0.10$ and selected values of $q$. Increasing the black-hole charge enhances the maximum of the energy density and displaces it towards smaller
    areal radii.}
    \label{fig02}
\end{figure}

Fig. \ref{fig02} illustrates the radial distribution of the Killing energy for different values of the black-hole charge. As $q$ increases from $0.00$ to $0.99$, the maximum of $\mathrm d\mathcal E_{<}/\mathrm dx$ increases from approximately $5.404$ to $6.783$, while its radial position decreases from $x\simeq 0.576$ to $x\simeq 0.428$. This behaviour indicates that the chiral soliton becomes more spatially concentrated around the event horizon as the charge increases. Despite the local enhancement of the energy density, the total exterior Killing energy decreases from $5.25269$ to $4.71147$, consistently with the analytical result established in Eq. \eqref{Eq44}.

To determine how the exterior Killing energy depends on the physical electric charge $Q$, we restore the energy scale $4\pi f/e$ according to Eq. \eqref{Eq16}. Since $q=Q^2/r_+^2$, differentiation with respect to $Q$ at constant horizon radius yields
\begin{align}
    \left.\frac{\mathrm{d}E}{\mathrm{d}Q}\right|_{r_+}=\frac{4\pi f}{e}\frac{\mathrm{d}\mathcal{E}}{\mathrm{d}q}\left.\frac{\mathrm{d}q}{\mathrm{d}Q}\right|_{r_+}=\frac{8\pi f Q}{e r_+^2}\frac{\mathrm{d}\mathcal{E}}{\mathrm{d}q}.
    \label{Eq51}
\end{align}
Furthermore, expanding the dimensionless Killing energy about the Schwarzschild limit ($q=0$), one finds
\begin{align}
    \mathcal{E}(q)-\mathcal{E}(0)\simeq q\left.\frac{\mathrm{d}\mathcal{E}}{\mathrm{d}q}\right|_{q=0}.
    \label{Eq52}
\end{align}
Substituting Eq. \eqref{Eq44} evaluated at $q=0$ into the expansion \eqref{Eq52} and using Eq. \eqref{Eq16} together with $q=Q^2/r_+^2$, we obtain
\begin{align}
    E(Q)-E(0)\simeq -\frac{4\pi f}{e}\frac{Q^2}{r_+^2}\int_h^\infty \mathcal{R}(x;0)\,\mathrm{d}x.
    \label{Eq53}
\end{align}
Since the exterior Killing energy depends on the electric charge through $Q^2$, its first
derivative with respect to $Q$ vanishes in the Schwarzschild limit. Moreover, the positivity of the integrated energy response implies that the dominant correction is quadratic and negative, irrespective of the sign of $Q$. Thus, introducing a small electric charge reduces the energy of the chiral configuration while preserving the horizon area. By contrast, Eq. \eqref{Eq2} implies that the black-hole mass increases according to $M(Q)-M(0)=Q^2/(2r_+)$. These opposite trends are consistent with the probe approximation, in which the chiral field responds to changes in the background geometry without contributing to its gravitational back-reaction.
\begin{figure}[!ht]
    \centering
    \includegraphics[width=0.95\linewidth]{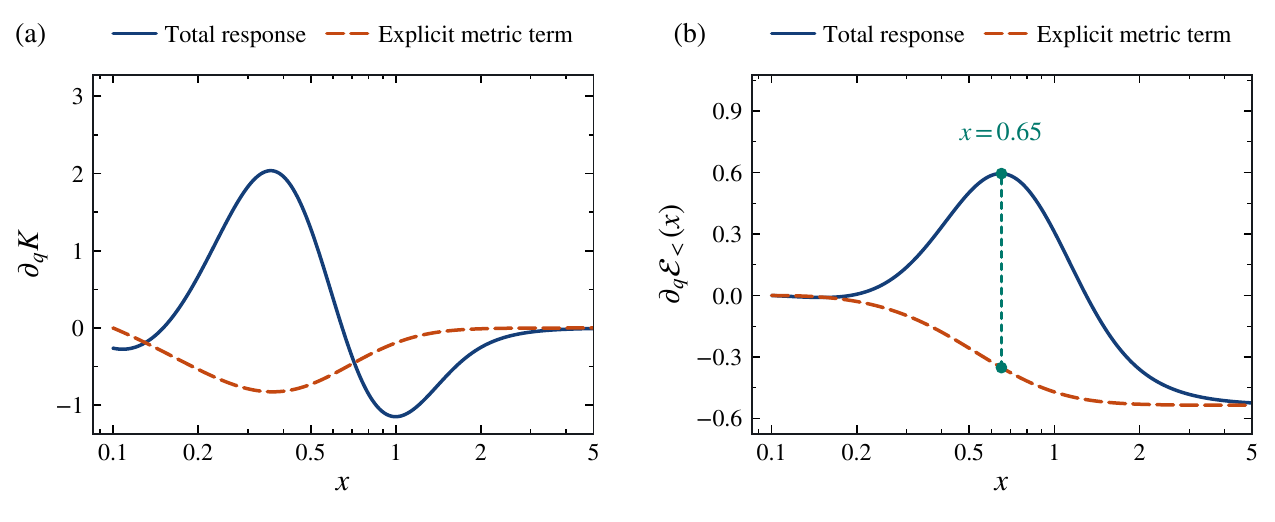}
    \caption{Radial dependence of the Killing energy response to variations in the charge parameter $q$ for $h=0.1$ and $q=0.50$. The dashed curve represents the explicit contribution from the metric variation, whereas the solid curve also accounts for the adjustment of the chiral profile. (a) Shows the local energy response per unit radial coordinate $x$. (b) Displays the cumulative response from the event horizon to radius $x$. The vertical segment at $x=0.65$ illustrates the contribution of the boundary term $NAF'u$. Both cumulative responses approach the same value, $-0.53584$, as $x\to\infty$.}
    \label{fig1}
\end{figure}

Fig. \ref{fig1} illustrates how variations in the black-hole charge redistribute the Killing energy of the chiral field outside the event horizon. As shown in Fig. \ref{fig1}(a), the explicit dependence of the metric on $q$ yields a nonpositive contribution to the energy response throughout the exterior region. However, the chiral profile also adjusts to the modified geometry, giving rise to a positive local response at intermediate radii. This contribution reaches a maximum near $x\simeq 0.4$ and subsequently decreases, becoming negative at larger radii. Thus, an increase in the black-hole charge can locally enhance the energy density despite reducing the total exterior Killing energy.

The cumulative effect of this redistribution is illustrated in Fig. \ref{fig1}(b). At $x=0.65$, the explicit metric contribution amounts to $-0.35212$, whereas the adjustment of the chiral profile contributes $+0.94727$ through the boundary term $NAF'u$. The latter outweighs the former, yielding $\rnd\rnE_{<}/\rnd q=+0.59515$. Consequently, the energy contained between the event horizon and $x=0.65$ increases with $q$, while the energy in the complementary region decreases at a rate of $-1.13099$. Combining both contributions, we recover the total energy
response $\frac{\rnd\rnE}{\rnd q}=0.59515-1.13099=-0.53584$.

Naturally, the convergence of both curves to the same asymptotic value reflects the cancellation of the boundary contributions associated with the adjustment of the chiral profile. Although this adjustment modifies the radial distribution of energy, its contribution to the first variation of the total energy vanishes by virtue of the stationarity of the chiral configuration. This redistribution describes the difference between neighbouring static configurations and does not imply a dynamical transport of energy across radial shells.

\subsection{Linear response of the chiral field and energy curvature}
\label{SubSect2.2}

The response of the Killing energy within a finite radial interval depends on both the explicit variation of the background geometry and the corresponding change in the chiral profile. Although the latter makes no contribution to the first derivative of the total energy, it plays a central role in determining its second derivative with respect to $q$. Therefore, it is necessary to determine how the stationary chiral configuration responds to variations in the
black-hole charge.

The field response $u=\partial F/\partial q$ satisfies an inhomogeneous Jacobi equation obtained by differentiating the stationarity condition of the energy functional with respect to $q$. To construct the corresponding differential operator, we first evaluate the second variation of the energy functional with respect to the chiral profile, keeping the background geometry unchanged. To our purpose, we consider a two-parameter perturbation of the stationary configuration, viz., 
\begin{align}
    F_{\lambda\mu}(x)=F(x)+\lambda\eta(x)+\mu\xi(x),
    \label{Eq54}
\end{align}
where $\lambda$ and $\mu$ are independent real parameters, and $\eta(x)$ and $\xi(x)$ are regular radial variations that preserve the asymptotic vacuum condition. Then, the second variation of the energy functional is
\begin{align}
    \delta^2\mathcal{E}[\eta,\xi]=\left.\frac{\partial^2}{\partial\lambda\,\partial\mu}\mathcal{E}[F_{\lambda\mu};q]\right|_{\lambda=\mu=0}.
    \label{Eq55}
\end{align}
Therefore, by expanding the radial derivative term, one obtains
\begin{align}
    (F_{\lambda\mu}')^2&=F'^2+2\lambda F'\eta'+2\mu F'\xi'+\lambda^2\eta'^2+\mu^2\xi'^2+2\lambda\mu\eta'\xi'.
    \label{Eq56}
\end{align}
Since the function $A(x,F)$ also depends explicitly on the chiral profile, the mixed variation of the radial kinetic term involves contributions from both $A$ and the radial derivative of $F$. Collecting the linear terms proportional to $\lambda\mu$, we find
\begin{align}
    \left.\partial_\lambda\partial_\mu \big(A(x,F_{\lambda\mu})(F_{\lambda\mu}')^2\big)\right|_0=2A\eta'\xi'+2A_F F'(\eta\xi'+\eta'\xi)+A_{FF}F'^2\eta\xi.
    \label{Eq57}
\end{align}
Within this framework, the mixed derivative of $V$ is $V_{FF}\eta\xi$. Hence, the Hessian $H[\eta,\xi]=\delta_F^2\rnE[\eta,\xi]$ is
\begin{align}
    H[\eta,\xi]=\int_{h}^{\infty}\,\mathrm d x\,\left[P\eta'\xi'+D(\eta\xi'+\eta'\xi)+W\eta\xi\right],
   \label{Eq58}
\end{align}
where $P=NA$, $D=NA_FF'$, and $W=V_{FF}+\tfrac12 NA_{FF}F'^2$. Furthermore, we highlight that $A_F=2\sin(2F)$, $A_{FF}=4\cos(2F)$ and $V_{FF}$ is announced in Eq. \eqref{Eq30}. Integrating $P\eta'\xi'$ and $D(\eta\xi)'$ by parts yields
\begin{align}
    H[\eta,\xi]&=[(P\eta'+D\eta)\xi]_h^\infty+\int_{h}^{\infty}\,\mathrm d x\,\xi\,\mathcal J\eta,
    \label{Eq59}
\end{align}
where $\mathcal J\eta=-(P\eta')'+U\eta$ and $U=W-D'$. 

To evaluate the boundary contribution in Eq. \eqref{Eq59}, let us examine the behavior of its coefficients near the event horizon. For $q<1$, the metric function admits the expansion
\begin{align}
    N(x,q)\simeq \frac{1-q}{h}z+\mathcal{O}(z^2),
    \label{Eq60}
\end{align}
with $z=x-h$. Since the chiral profile and its first derivative remain finite at the horizon, the definitions $P=NA$ and $D=NA_FF'$ imply that
\begin{align}
    P\simeq \mathcal{O}(z) \qquad \mathrm{and} \qquad D\simeq \mathcal{O}(z).
    \label{Eq61}
\end{align}
Therefore, the regularity of the radial perturbations ensures that
\begin{align}
        (P\eta'+D\eta)\xi=\mathcal{O}(z)\to 0 \qquad \text{as} \qquad x\to h^+.
    \label{Eq62}
\end{align}
Meanwhile, at spatial infinity, the asymptotic behavior of the chiral profile, $F=\mathcal{O}(x^{-2})$ and $F'=\mathcal{O}(x^{-3})$, together with $A_F=2\sin(2F)$, yields
\begin{align}
    P\simeq \mathcal{O}(x^2) \qquad \mathrm{and} \qquad D\simeq\mathcal{O}(x^{-5}).
    \label{Eq63}
\end{align}
For radial perturbations satisfying the asymptotic vacuum conditions $\eta,\xi=\mathcal{O}(x^{-2})$ and $\eta',\xi'=\mathcal{O}(x^{-3})$, it follows that $P\eta'\xi\simeq \mathcal{O}(x^{-3})$ and $D\eta\xi\simeq \mathcal{O}(x^{-9})$. Hence, the boundary contribution vanishes at both endpoints, $\left[(P\eta'+D\eta)\xi\right]_h^\infty=0$. Therefore, under these conditions, the second variation of the energy functional can be expressed as
\begin{align}
    H[\eta,\xi]=\int_h^\infty \xi\,\mathcal{J}\eta\,\rnd x.
    \label{Eq64}
\end{align}
Taking $\xi=\eta$ and integrating the differential term by parts, one concludes
\begin{align}\nonumber
    H[\eta,\eta]&=\int_h^\infty\eta\left[-(P\eta')'+U\eta\right]\rnd x\\ \nonumber 
    &=-\left[P\eta\eta'\right]_h^\infty+\int_h^\infty\left(P\eta'^2+U\eta^2\right)\rnd x\\
    &=\int_h^\infty\left(P\eta'^2+U\eta^2\right)\rnd x.
    \label{Eq65}
\end{align}
The quadratic form above determines the second-order variation of the Killing energy under radial perturbations of the stationary chiral configuration. Since $P=NA>0$ throughout the exterior region ($x>h$), the contribution associated with radial gradients is nonnegative. Therefore, the sign of the second variation depends on the interplay between this positive contribution and the effective potential $U$. Subsequently, a negative second variation requires $U$ to be negative over some radial interval, although this condition alone is insufficient to establish instability.

To obtain an explicit expression for the effective potential $U=W-D'$ in terms of the chiral profile and its first derivative, it is convenient to exploit the radial field equation. Recalling that $P=NA$ and $D=NA_FF'$, we can rewrite the latter as $D=(A_F/A)PF'$. Differentiating with respect to the radial coordinate, we obtain
\begin{align}
    D'=\frac{A_F}{A}(PF')'+PF'\left(\frac{A_F}{A}\right)'.
    \label{Eq66}
\end{align}
Once $A(x,F)=x^2+2\sin^2F$, its total radial derivative is $A'=2x+A_FF'$, whereas $A_F'=A_{FF}F'$. Consequently,
\begin{align}
    \left(\frac{A_F}{A}\right)'=\frac{(AA_{FF}-A_F^2)F'-2xA_F}{A^2}.
    \label{Eq67}
\end{align}

Substituting Eqs. \eqref{Eq66} and \eqref{Eq67} into $U=W-D'$ and using the radial equation \eqref{Eq22} to eliminate $(PF')'$ gives
\begin{align}
    U=V_{FF}-\frac{A_F V_F}{A}+\frac{N}{A}\left[2x A_F F'-\tfrac12(AA_{FF}-A_F^2)F'^2\right].
    \label{Eq68}
\end{align}

To obtain the source of the linear response, we differentiate the first variation with respect to $q$ while holding both $ $ and the function $\eta$ constant. Only $N$ depends explicitly on $q$, so the resulting linear functional
\begin{align}
    g[\eta]=\left.\partial_q\delta_F\rnE[\eta]\right|_F=\rnint N_q\left(AF'\eta'+\tfrac12 A_FF'^2\eta\right).
    \label{Eq69}
\end{align}
For stationary configurations, taking the total derivative of the stationarity condition $\delta_F\rnE[\eta]=0$ with respect to $q$, while accounting for the implicit dependence of the chiral profile on $q$, yields $H[u,\eta]+g[\eta]=0$ for every admissible variation $\eta$ independent of $q$. In this case, one notes that the surface term $[N_qAF'\eta]_h^\infty$ vanishes since $N_q(h)=0$ and $N_qAF'\simeq \mathcal O(x^{-2})$ at infinity. Equating the coefficient of $\eta$ to zero, we obtain
\begin{align}
    \mathcal J u=(N_qAF')'-\frac{1}{2}N_q A_FF'^2=\frac{hPF'}{(x-qh)^2}-\frac{hV_F}{x-qh}.
    \label{Eq70}
\end{align}
The second equality follows by writing $N_qAF'=(N_q/N)PF'$ and using \eqref{Eq22}. The terms proportional to $A_F F'^2$ then cancel\footnote{Substituting the radial field equation $(PF')'=V_F+\tfrac{1}{2}NA_FF'^2$, the terms proportional to $A_FF'^2$ cancel identically, since \begin{equation*}\frac{N_q}{N}\left(\frac{1}{2}NA_FF'^2\right)-\frac{1}{2}N_qA_FF'^2=\frac{1}{2}\left(\frac{N_q}{N}N-N_q\right)A_FF'^2=0.\end{equation*}}. The source has no definite sign, so the sign of $\rnd\rnE/\rnd q$ alone cannot predict how $F_h$ changes.

To determine the horizon boundary condition for the field response $u$, we recall that the radial derivative of the chiral profile at the event horizon is given by Eq. \eqref{Eq28},
namely,
\begin{align}
    F'_h=S(F_h,q)=\frac{V_{F,h}}{n_1A_h} \qquad \mathrm{with} \qquad n_1=\frac{1-q}{h}.
    \label{Eq71}
\end{align}
Since $F_h$ depends implicitly on the charge parameter $q$, the total derivative of $S$ with respect to $q$ reads
\begin{align}
    u'_h=\frac{\rnd S}{\rnd q}=\frac{\partial S}{\partial F_h}u_h+\frac{\partial S}{\partial q},
    \label{Eq72}
\end{align}
where $u_h=\rnd F_h/\rnd q$. The explicit dependence on $q$ enters through $n_1$, for which
\begin{align}
    \frac{\partial}{\partial q}\left(\frac{1}{n_1}\right)=\frac{1}{n_1(1-q)}.
    \label{Eq73}
\end{align}
On the other hand, differentiation with respect to $F_h$ yields
\begin{align}
    \frac{\partial}{\partial F_h}\left(\frac{V_{F,h}}{A_h}\right)=\frac{A_hV_{FF,h}-A_{F,h}V_{F,h}}{A_h^2}.
    \label{Eq74}
\end{align}
Combining these results, we obtain the horizon boundary condition for the inhomogeneous Jacobi equation\footnote{The Jacobi equation arises from the linearization of the Euler-Lagrange equations about a stationary configuration, and its differential operator is closely related to the second variation of the corresponding functional \cite{francaviglia2005}. When the background geometry depends on an external parameter, differentiation with respect to this parameter generally introduces a nonvanishing source term, leading to an inhomogeneous Jacobi equation \cite{Ghosh2018}. In the present case, this source originates from the explicit dependence of the metric function $N(x,q)$ on the charge parameter $q$ and governs the linear response of the chiral profile to variations in the black-hole charge.}, i.e.,
\begin{align}
    u'_h=\frac{A_hV_{FF,h}-A_{F,h}V_{F,h}}{n_1A_h^2}u_h+\frac{F'_h}{1-q}.
    \label{Eq75}
\end{align}

Although Eq. \eqref{Eq75} determines the radial derivative of the field response at the event horizon in terms of $u_h$, the value of $u_h$ itself must be determined by imposing the asymptotic vacuum condition. Recalling Eq. \eqref{Eq35}, the asymptotic behavior of the chiral profile is
\begin{align}
    F(x;q)\simeq\frac{12C(q)}{\Delta^2}Q_1(y).
    \label{Eq76}
\end{align}
Accordingly, at a sufficiently large radius $R$, the boundary condition \eqref{Eq38} can be rewritten as
\begin{align}
    F'(R;q)+\gamma(R;q)F(R;q)=0,
    \label{Eq77}
\end{align}
where
\begin{align}
    \gamma(R;q)=-\frac{2}{\Delta}\frac{Q_1'(y_R)}{Q_1(y_R)}.
    \label{Eq78}
\end{align}
Differentiating the outer boundary condition with respect to $q$ at constant $R$, one arrives at
\begin{align}
    u'(R;q)+\gamma(R;q)u(R;q)=-\frac{\partial\gamma(R;q)}{\partial q}F(R;q).
    \label{Eq79}
\end{align}
The inhomogeneous term on the right-hand side accounts for the dependence of the asymptotic decay of the chiral profile on the background geometry. Together with regularity condition \eqref{Eq75}, this condition completes the boundary value problem for the field response $u$.

The knowledge of $u$ also allows us to determine how the first derivative of the Killing energy changes as the black-hole charge increases. Although the stationarity of the energy functional eliminates the direct contribution of $u$ to the first derivative of the total energy, the dependence of the stationary profile on $q$ must be taken into account when evaluating its second derivative. Indeed, since the horizon radius $h$ remains unchanged and the metric function $N(x,q)$ depends linearly on $q$, we have $N_{qq}=0$. Consequently, differentiating the energy response given in Eq. \eqref{Eq44} with respect to $q$ yields
\begin{align}
    \frac{\rnd^2\rnE}{\rnd q^2}=\rnint N_q\left(AF'u'+\tfrac12 A_FF'^2u\right)=g[u]=-H[u,u].
    \label{Eq80}
\end{align}
Eq. \eqref{Eq80} establishes a direct relationship between the second derivative of the Killing energy with respect to the charge parameter and the Hessian of the energy functional evaluated along the field response $u$. Whenever the linearized operator is invertible, the variational identity $H[u,\eta]+g[\eta]=0$ implies that $u=-H^{-1}g$, where $H^{-1}g$ is defined through $H[H^{-1}g,\eta]=g[\eta]$ for every admissible variation $\eta$. Consequently, if the Hessian is nonnegative, the Killing energy satisfies
\begin{align}
    \frac{\rnd^2\rnE}{\rnd q^2}=-H[u,u]\leq 0,
    \label{Eq81}
\end{align}
implying that the energy is a concave function of $q$ over the interval in which this condition holds. Physically, this means that the reduction in the exterior Killing energy per unit increase in $q$ becomes more pronounced whenever $H[u,u]>0$. However, the converse does not necessarily hold, since the charge-induced variation $u$ probes only one direction in the space of admissible radial perturbations.

\begin{figure}[!ht]
    \centering
    \includegraphics[width=0.95\linewidth]{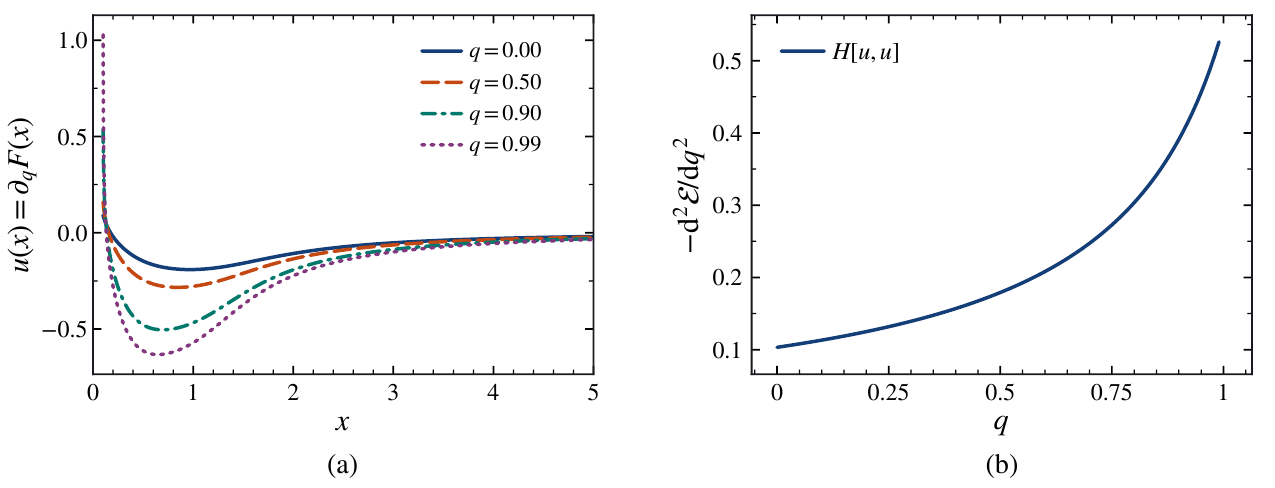}
    \caption{Response of the chiral profile and the exterior Killing energy to variations in the charge parameter $q$ for $h=0.1$. (a) Radial dependence of the field response $u=\partial F/\partial q$ obtained by solving the inhomogeneous Jacobi equation \eqref{Eq70} for $q=0$, $0.5$, $0.9$, and $0.99$. In all cases, the field response changes sign near the event horizon. (b) Second-order response of the Killing energy vs. $q$.}
    \label{fig2}
\end{figure}

For a dimensionless horizon radius $h=0.1$, Fig. \ref{fig2}(a) shows the radial response $u=\partial F/\partial q$ obtained from Eq. \eqref{Eq70} with boundary conditions \eqref{Eq75} and \eqref{Eq79}. Fig. \ref{fig2}(b) compares the Hessian $H[u, u]$ in Eq. \eqref{Eq80} with independent finite-difference estimates of $-\mathrm{d}^2\mathcal{E}/\mathrm{d}q^2$ obtained from the stationary energies. As shown in Fig. \ref{fig2}(a), the field response changes sign in the vicinity of the event horizon, indicating that the chiral profile responds differently to variations in the black-hole charge across distinct radial regions. To understand the physical significance of this behavior, consider a radial position $x_c(q)$ at which the chiral
profile assumes a prescribed value $F_c$, such that $F(x_c(q);q)=F_c$. Differentiating this relation with respect to $q$ yields
\begin{align}
    \frac{\rnd x_c}{\rnd q}=-\frac{u(x_c;q)}{F'(x_c;q)}.
    \label{Eq82}
\end{align}
For a monotonically decreasing profile, $F'<0$, a positive response $u$ corresponds to an outward displacement of the radial position associated with $F_c$, whereas a negative response corresponds to an inward displacement. These displacements characterize the differences between neighboring stationary configurations.

The radial position at which $u$ vanishes decreases from $x=0.17459$ at $q=0$ to $x=0.13218$ at $q=0.99$. For $q=0.50$, the zero occurs at $x=0.15518$, while the minimum of $u$ is attained at $x=0.84302$. At the zero of $u$, the boundary contribution $NAF'u$ vanishes, explaining why the two cumulative energy responses displayed in Fig. \ref{fig1}(b) coincide at this radius.

Fig. \ref{fig2}(b) further shows that $H[u,u]$ remains positive for all sampled values of $q$, indicating that the exterior Killing energy exhibits negative curvature throughout the investigated configurations. The solid curve represents the Hessian evaluated using the numerical solution of the inhomogeneous Jacobi equation.

Naturally, the results presented in Fig. \ref{fig2} reveal that, although the response of the chiral profile changes sign across the exterior region, the second derivative of the Killing energy remains negative for all investigated values of $q$. Consequently, the reduction in the exterior Killing energy becomes progressively more pronounced as the charge parameter increases at constant horizon area. From a variational perspective, this behavior reflects the positivity of the Hessian along the particular perturbation induced by variations in $q$.

\subsection{Linear stability and metric background}\label{Sec3.3 }

For a time-dependent hedgehog ansatz, Eq. \eqref{Eq5} gives the orthonormal components
\begin{align}
    \boldsymbol{\ell}_{(0)}=\frac{\partial_t F}{\sqrt{N}}\,\mathbf{\hat{n}} \qquad  \mathrm{and} \qquad  \boldsymbol{\ell}_{(r)}=\sqrt{N}\,\partial_r F\,\mathbf{\hat{n}}.
    \label{Eq83}
\end{align}
These vectors are parallel, so that $[L_t,L_r]=0$. Furthermore, using $a=N(\partial_r F)^2$, $b=\sin^2 F/r^2$ and $\chi=(\partial_t F)^2/N$, the traces in Eq. \eqref{Eq7} become
\begin{align}
    \operatorname{Tr}(L_\mu L^\mu)=-2(a+2b-\chi) \qquad \mathrm{and} \qquad \operatorname{Tr}([L_\mu,L_\nu][L^\mu,L^\nu])=-16(2ab+b^2-2\chi b).
    \label{Eq84}
\end{align}
Each angular component is orthogonal to $\mathbf n$, so $|\boldsymbol{\ell}_{(0)}\times\boldsymbol{\ell}_{(i)}|^2=\chi b$ for $i=\theta,\varphi$. Raising the time index reverses the sign of both contributions to the commutator trace. Therefore, substitution into Eq. \eqref{Eq3} gives the kinetic density $(f^2/2+b/e^2)\chi$.

Meanwhile, adopting $\hat t=ef t$, $x=ef r$ and $\dot F=\partial_{\hat t}F$, angular integration gives
\begin{align}
    4\pi\!\int\! \mathrm dt\,\mathrm dr\,r^2\,\left(\frac{f^2}{2}+\frac{\sin^2 F}{e^2r^2}\right)\frac{(\partial_t F)^2}{N}=\frac{4\pi}{e^2}\!\int\!\mathrm d\hat t\,\mathrm dx\, \frac{x^2+2\sin^2 F}{2N}\dot F^2.
    \label{Eq85}
\end{align}
Combining this expression with Eqs. \eqref{Eq18}-\eqref{Eq20} yields the radial action
\begin{align}
    S_{\mathrm{rad}}=\frac{4\pi}{e^2}\int\!\mathrm d\hat t\int_h^\infty\!\mathrm dx\,\left[\frac{A}{2N}\dot F^2-\frac{NA}{2}F'^2-V\right].
    \label{Eq86}
\end{align}
Here, the quartic Skyrme term contributes $2\sin^2 F$ to $A$ in both derivative terms. The geometry weights the time derivative by $1/N$ and the radial derivative by $N$.

%\subsubsection{Radial fluctuations and the conditions for growth}
To investigate the radial stability of a static solution of Eq. \eqref{Eq22}, we introduce a small time-dependent perturbation of the chiral profile, i.e., 
\begin{align}
    F(\hat t,x)=F_0(x)+\lambda\xi(\hat t,x),
    \label{Eq87}
\end{align}
where $\lambda$ is a dimensionless expansion parameter and $\xi(\hat t,x)$ denotes a real radial perturbation. Since the unperturbed configuration is static, $\dot F_0=0$ implies $\dot F=\lambda\dot\xi$. Consequently, expanding the kinetic term in powers of $\lambda$ yields
\begin{align}
    A(x,F)\dot F^2=\lambda^2 A(x,F_0)\dot\xi^2+\mathcal O(\lambda^3).
    \label{Eq88}
\end{align}
Thus, the perturbation of the coefficient $A$ contributes to the kinetic term only at cubic order. Furthermore, the term linear in $\lambda$ vanishes by virtue of the stationarity of the action under admissible variations of the chiral field. Recalling the expression for the Hessian given in Eq. \eqref{Eq58} and evaluating all coefficients on the unperturbed configuration $F_0$, one obtains the quadratic contribution to the radial action \eqref{Eq86}, viz.,
\begin{align}
    S^{(2)}=\frac{2\pi}{e^2}\int\!\mathrm d\hat t\int_h^\infty\!\mathrm dx\,\left[\rho\dot\xi^2-P\xi'^2-2D\xi\xi'-W\xi^2\right],
    \label{Eq89}
\end{align}
where $\rho=\frac{A}{N}$ and $P=NA$. In the mixed term, $-2D\xi\xi'=D'\xi^2-(D\xi^2)'$. Therefore, the bulk coefficient of $-\xi^2$ is $U=W-D'$, as in Eq. \eqref{Eq59}. For a variation of compact support, integration by parts in both $\hat t$ and $x$ gives
\begin{align}
    \delta S^{(2)}=-\frac{4\pi}{e^2}\int\!\mathrm d\hat t\int_h^\infty\!\mathrm dx\,\left[\rho\ddot\xi-(P\xi')'+U\xi\right]\delta\xi.
    \label{Eq90}
\end{align}
Thus, $\rho\ddot\xi+\mathcal J\xi=0$, and a mode $\xi=e^{-i\omega\hat t}\eta(x)$ satisfies
\begin{align}
    \mathcal J\eta\equiv-(P\eta')'+U\eta=\omega^2\rho\,\eta.
    \label{Eq91}
\end{align}

To investigate the propagation of radial perturbations in the black-hole exterior, it is convenient to recast the radial mode equation into a Schrödinger-like form. To accomplish our purpose, we introduce the tortoise coordinate $x_*$, defined by $\frac{\mathrm dx_*}{\mathrm dx}=\frac{1}{N(x,q)}$, which maps the exterior region $h<x<\infty$ onto the entire
real line $-\infty<x_*<\infty$. Since $\partial_{x_*}=N\partial_x$, the radial derivative term becomes $P\eta'=A\frac{\mathrm d\eta}{\mathrm dx_*}$. Consequently, multiplying the radial mode equation \eqref{Eq91} by $N$ and recalling that $\rho=A/N$, we obtain
\begin{align}
    -\frac{\mathrm d}{\mathrm dx_*}\left(A\frac{\mathrm d\eta}{\mathrm dx_*}\right)+NU\eta=\omega^2 A\eta.
    \label{Eq92}
\end{align}
The radial dependence of $A$, inherited from the stationary chiral configuration and the spherical geometry, introduces a first-order derivative term in the perturbation equation \eqref{Eq92}. To eliminate this contribution, we redefine the radial perturbation amplitude as $\psi=\sqrt{A}\,\eta$. Under this transformation, one finds
\begin{align}
    \frac{\mathrm d}{\mathrm dx_*}\left(A\frac{\mathrm d\eta}{\mathrm dx_*}\right)=\sqrt{A}\frac{\mathrm d^2\psi}{\mathrm dx_*^2}-\psi\frac{\mathrm d^2\sqrt{A}}{\mathrm dx_*^2}.
    \label{Eq93}
\end{align}
Substituting this identity into the preceding equation and dividing by $\sqrt{A}$ yields the Schr\"odinger-like equation governing the radial perturbations of the chiral field, i.e.,
\begin{align}
    -\frac{\mathrm d^2\psi}{\mathrm dx_*^2}+V_{\mathrm{rad}}\psi=\omega^2\psi,
    \label{Eq94}
\end{align}
with
\begin{align}
    V_{\mathrm{rad}}=\frac{NU}{A}+\frac{1}{\sqrt A}\frac{\mathrm d^2\sqrt A}{\mathrm dx_*^2}.
    \label{Eq95}
\end{align}
Near the nonextremal event horizon, the metric function behaves as $N=n_1z+\mathcal{O}(z^2)$, where $z=x-h$ and $n_1=(1-q)/h$. Since the background solution is regular at the horizon, $A_h>0$ and $U$ remains finite. Moreover, the relation $\partial_{x_*}=N\partial_x$ implies that $\partial_{x_*}^2\sqrt{A}=N\partial_x(N\partial_x\sqrt{A})=\mathcal{O}(z)$. Consequently, both contributions to the effective potential vanish at the horizon, yielding $V_{\mathrm{rad}}=\mathcal{O}(z)$. At spatial infinity, the asymptotic behaviour of the chiral profile, $F_0=\mathcal{O}(x^{-2})$, implies that $A=x^2+\mathcal{O}(x^{-4})$ and $U=2+\mathcal{O}(x^{-4})$. Since the second term in Eq. \eqref{Eq95} contributes only at order $x^{-3}$, the effective potential behaves as $V_{\mathrm{rad}}=2x^{-2}+\mathcal{O}(x^{-3})$. Although the perturbation is restricted to the radial profile, the angular gradients of the hedgehog configuration give rise to the asymptotic centrifugal barrier $2x^{-2}$.

The kinetic term in the quadratic action \eqref{Eq89} determines the natural weight $\rho=A/N$ in the norm of the radial perturbation $\eta$. Under the transformation $\psi=\sqrt{A}\,\eta$ with $\mathrm{d}x_*=\mathrm{d}x/N$, the corresponding weighted norm coincides with the standard $L^2(\mathbb{R})$ norm of $\psi$. For a bound radial mode, this norm must be finite, and the eigenfunction $\psi$ must decay to zero both at the event horizon and at spatial infinity. Accordingly, the normalisability and boundary conditions require
\begin{align}
    \int_h^\infty \rho\,|\eta|^2\,{\rm d}x=\int_{\mathbb R}|\psi|^2\,{\rm d}x_*<\infty \qquad \mathrm{with} \qquad \lim_{x_*\to\pm\infty}\psi(x_*)=0.
    \label{eq:chiral_norm}
\end{align}
Since $\sqrt A\sim x$ at infinity, a bound mode requires $x\eta\to0$. For a growing perturbation $e^{-i\omega\hat t}\eta$ with $\mathrm{Im}\,\omega>0$, regularity at the future horizon and the absence of incoming radiation at infinity select
\begin{align}
    \psi\sim \begin{cases}  C_{\rm H}e^{-i\omega x_*}, & x_*\to-\infty,\\  C_\infty e^{+i\omega x_*}, & x_*\to+\infty. \end{cases}
    \label{eq:chiral_grow_bc}
\end{align}
The mode decays at both endpoints. Therefore, multiplying Eq. \eqref{Eq94} by $\psi^*$ and integrating by parts, one obtains that
\begin{align}
    \omega^2\int_{\mathbb R}|\psi|^2\,{\rm d}x_*=\int_{\mathbb R}\left(|\partial_{x_*}\psi|^2+V_{\rm rad}|\psi|^2\right){\rm d}x_*\equiv \mathcal Q[\psi].
    \label{eq:chiral_rayleigh}
\end{align}
On $[-L,L]$, let $\psi_1$ denote the normalised eigenfunction of Eq. (99) with the lowest Dirichlet eigenvalue $\omega_1^2$. By the Sturm oscillation theorem, $\psi_1$ can be chosen strictly positive in $(-L,L)$. Therefore, we define
\begin{align}
    S=\frac{d}{dx_*}+\mathcal{W} \qquad \mathrm{and} \qquad S^\dagger=-\frac{d}{dx^*}+\mathcal{W}
\end{align}
where 
\begin{align}
    \mathcal W(x_*)=-\frac{1}{\psi_1(x_*)}\frac{d\psi_1(x_*)}{dx_*}=-\frac{d}{dx_*}\ln\psi_1(x_*).
\end{align}
Since $\psi_1(x_*)$ is strictly positive throughout the open interval $(-L,L)$, $\mathcal W(x_*)$ is real and regular in its interior. Accordingly, the radial Hamiltonian admits the factorisation.

The corresponding factorisation of the radial Hamiltonian reads
\begin{align}
    \mathcal H_{\rm rad}=S^\dagger S+\omega_1^2=-\frac{\mathrm d^2}{\mathrm dx_*^2}+\mathcal W^2-\frac{\mathrm d\mathcal W}{\mathrm dx_*}+\omega_1^2,
    \label{eq:radial_factor}
\end{align}
where $\omega_1^2$ denotes the lowest eigenvalue of the radial operator on the finite integration domain. Comparison with Eq. \eqref{Eq94} yields 
\begin{align}
    \mathcal W^2-\frac{\mathrm d\mathcal W}{\mathrm dx_*}=V_{\rm rad}-\omega_1^2.
\end{align}

By construction, the ground-state eigenfunction satisfies $S\psi_1=0$. Integrating this first-order differential equation yields the normalised eigenfunction, viz., 
\begin{align}
    \psi_1(x_*)=\mathcal N\,\exp\left[-\int_0^{x_*}\mathcal W(s)\,\mathrm ds\right],
    \label{eq:radial_ground}
\end{align}
where $\mathcal N$ is determined by the normalisation condition. Although $\mathcal W$ has simple poles at the endpoints, the Dirichlet boundary conditions ensure that the boundary contribution arising from integration by parts vanishes. Consequently, for any admissible eigenfunction, the factorisation implies
\begin{align}
    \omega_n^2=\omega_1^2+\frac{\displaystyle\int_{-L}^L |S\psi_n|^2\,\mathrm dx_*}{\displaystyle\int_{-L}^L |\psi_n|^2\,\mathrm dx_*}\geq\omega_1^2.
\end{align}
Thus, a positive lowest eigenvalue excludes negative modes on this interval. On the full
exterior the continuum reaches $\omega^2=0$.

Furthermore, let $\psi_0$ solve Eq. \eqref{Eq94} at $\omega=0$ with $\psi_0\to1$ and $\partial_{x_*}\psi_0\to0$ as $x_*\to-\infty$. If $\psi_0>0$ on the real line, writing $\psi=\psi_0 v$ in Eq. \eqref{eq:chiral_rayleigh} and integrating by parts gives
\begin{align}
    \mathcal Q[\psi]=\int_{\mathbb{R}}\,\psi_0^2\left\vert \partial_{x_*}\left(\frac{\psi}{\psi_0}\right)\right\vert^2\,dx_*\geq 0.
    \label{e110}
\end{align}
Hence, this identity holds for smooth perturbations of compact support and extends by closure to the quadratic form domain. It rules out negative eigenvalues and exponentially growing radial modes. For the static response $u$, set $j_0=\psi_0/\sqrt{A}$. Since $[P(j_0'/j_0)u^2]_h^\infty=0$, one concludes that  
\begin{align}
    H[u,u]=\int_h^\infty\,Pj_0^2[(u/j_0)']^2\,dx.
\end{align}

\begin{figure}[!ht]
    \centering
    \includegraphics[width=\linewidth]{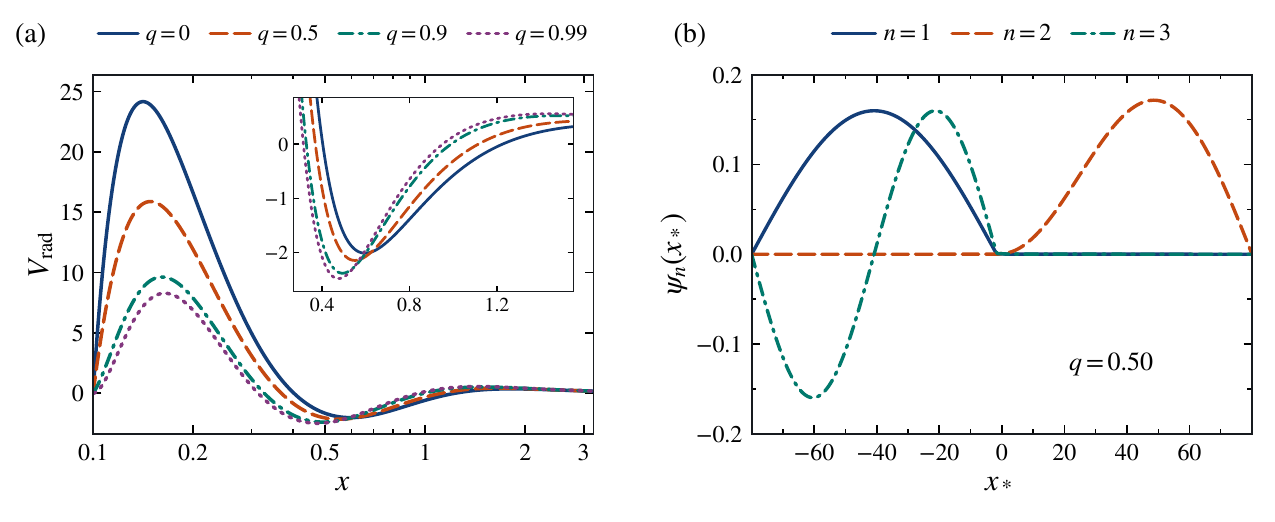}
    \caption{Radial perturbations of the chiral field at $h=0.1$. (a) Effective potential for four values of $q$. The inset shows the potential well on a linear radial scale. (b) First three normalised eigenfunctions $\psi_n(x_*)$ for $q=0.50$.}
    \label{fig3}
\end{figure}

Finally, we examine the linear stability of the chiral configurations against radial perturbations, we solve Eq. \eqref{Eq94} numerically for $h=0.1$ and $q=0,0.01,\ldots,0.99$. For each value of the charge parameter, the stationary profile $F_0(x)$ obtained from Eq. \eqref{Eq22} determines the effective potential $V_{\rm rad}$ through Eq. \eqref{Eq95}. The numerical analysis aims to determine whether the negative region of the effective potential supports bound states with $\omega^2<0$, whose existence would imply the development of exponentially growing radial perturbations. The resulting effective potentials and the corresponding radial eigenfunctions are presented in Fig. \ref{fig3}(a) and \ref{fig3}(b).

Fig. \ref{fig3}(a) shows how the charge parameter $q$ affects the radial potential at $h=0.1$. As $q$ increases from $0$ to $0.99$, the height of the inner barrier decreases from $24.163$ to $8.291$. Over the same range, the minimum of $V_{\rm rad}$ moves towards the event horizon, from $x=0.5966$ to $x=0.4743$, and deepens from $-2.012$ to $-2.480$. The deeper well raises the question of whether the radial operator develops a negative eigenvalue.

To address this question, we solved Eq. \eqref{Eq22} by fourth-order collocation method introducing the logarithmic radial coordinate $\ell=\mathrm{ln}(x-h)$ for $q=0,0.01,\ldots,0.99$, using the horizon expansion \eqref{Eq27}-\eqref{Eq29} at $x-h=10^{-8}$ and the outer condition \eqref{Eq38} at $R=360$. For each profile, we evaluated $V_{\rm rad}$ from Eqs \eqref{Eq23a}, \eqref{Eq68} and \eqref{Eq95} outwards from $x-h=10^{-14}$. The solution remained positive in all cases and approached the growing asymptotic form, i.e., $\psi\sim a_qx^2$ with $a_q>0$. Therefore, the factorisation in Eq. \eqref{e110} provides numerical evidence for the absence of exponentially growing radial modes. Furthermore, it also explains the negative energy curvature in Fig. \eqref{fig2}(b), since Eq. \eqref{Eq80} gives $\mathrm d^2\mathcal E/\mathrm dq^2=-H[u,u]$.

Fig. \ref{fig3}(b) displays the first three eigenfunctions for $q=0.50$ and $L=80$, normalised by $\int_{-L}^{L}|\psi_n|^2\,\mathrm d x_*=1$. The first and third eigenfunctions are concentrated on the horizon side of the inner barrier, whereas the second lies predominantly on its outer side. The corresponding values of $\omega_n^2$ are $1.6081\times10^{-3}$, $3.1132\times10^{-3}$ and $6.4323\times10^{-3}$. The lowest eigenvalue is positive for all sampled charges at $L=80$. Its dependence on $L$ is essential to its interpretation. For $q=0.50$, increasing $L$ from $80$ to $160$ and $320$ reduces $\omega_1^2$ from $1.6081\times10^{-3}$ to $3.9365\times10^{-4}$ and $9.7390\times10^{-5}$, respectively. Naturally, the discrete levels arise from the finite boundaries. On the full exterior, $V_{\rm rad}$ vanishes at both ends and the continuous spectrum extends down to zero.

Meanwhile, for real $\omega>0$, the asymptotic solutions of Eq. \eqref{Eq94} are oscillatory. Since $V_{\rm rad}=2x^{-2}+\mathcal O(x^{-3})$ at spatial infinity, the two independent solutions approach $e^{\pm i\omega x_*}$. In this case, their Wronskian is nonzero, so the condition $\psi_\omega\to0$ eliminates both amplitudes. Consequently, the positive spectrum contains no normalisable bound modes. Therefore, to examine wave propagation in this continuum, we consider a wave of unit amplitude incident from spatial infinity and impose purely ingoing propagation at the future horizon. Therefore, assuming the time dependence $e^{-i\omega\hat t}$, the scattering conditions are
\begin{align}
    \psi_\omega\sim\begin{cases}  \mathcal T_\omega e^{-i\omega x_*}, & x_*\to-\infty,\\
    e^{-i\omega x_*}+\mathcal R_\omega e^{i\omega x_*}, & x_*\to+\infty.\end{cases}  \label{eq:chiral_scattering}
\end{align}
Here, $\mathcal R_\omega$ and $\mathcal T_\omega$ is the reflection and transmission amplitudes. Since $\sqrt A\sim x$, the original chiral perturbation satisfies
\begin{align}
    \eta_\omega(x)=\frac{\psi_\omega}{\sqrt A}=\frac{e^{-i\omega x_*}+\mathcal R_\omega e^{i\omega x_*}}{x}+\mathcal O(x^{-2}) \qquad \mathrm{when} \qquad x\to\infty.
    \label{eq:chiral_field_decay}
\end{align}
\begin{figure}[!ht]
    \centering
    \includegraphics[width=\linewidth]{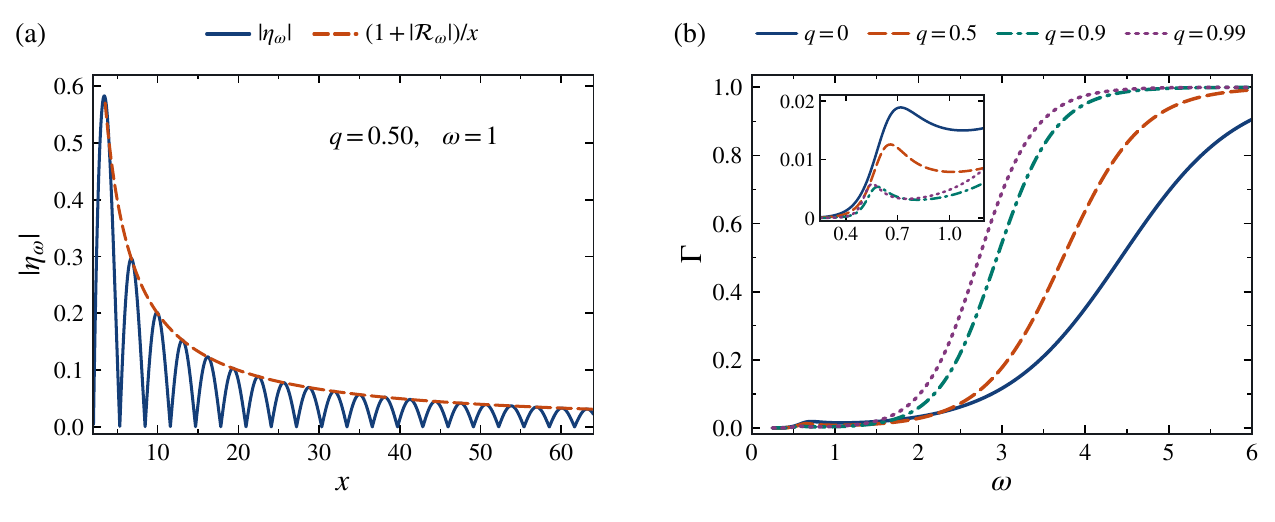}
    \caption{Radial wave propagation at $h=0.1$. (a) Modulus of the chiral perturbation $\eta_\omega$ for $q=0.50$  and $\omega=1$. The dashed curve gives the leading asymptotic envelope $(1+|\mathcal R_\omega|)/x$. (b) Transmission probability $\Gamma=|\mathcal T_\omega|^2$ as a function of frequency for four values of $q$. The inset resolves the local maxima at low frequencies.}
    \label{fig4}
\end{figure}

Fig. \ref{fig4}(a) illustrates the distinction between the transformed wave $\psi_\omega$ and the physical perturbation $\eta_\omega$. Interference between the incident and reflected waves produces the oscillations in $|\eta_\omega|$, while the factor $1/\sqrt A$ accounts for the decrease in their amplitude. For $q=0.50$ and $\omega=1$, the maximum of $|\eta_\omega|$ decreases from $0.07797$ to $0.03939$ and $0.01979$ as $X$ increases from $25$ to $50$ and $100$, respectively. This $x^{-1}$ decay preserves the asymptotic vacuum. Nevertheless, the kinetic norm of a monochromatic wave diverges because $\rho\sim x^2$.

Meanwhile, we note that the conservation of the radial flux gives $\Gamma=|\mathcal T_\omega|^2=1-|\mathcal R_\omega|^2$. Fig. \ref{fig4}(b) shows that the influence of charge on transmission depends on frequency. At $\omega=3$, the incident wave lies below the peak of the inner barrier for $q=0$ and above it for $q=0.99$. The transmitted fraction increases from $0.1162$ to $0.6908$ between these two configurations. At $\omega=1$, the same change in $q$ reduces $\Gamma$ from $0.01514$ to $0.00480$. The inset further shows that the low-frequency maximum shifts from $\omega\simeq0.72$ at $q=0$ to $\omega\simeq0.55$ at $q=0.99$. Thus, the charge modifies the transmission of radial waves even though all nonextremal configurations examined remain linearly stable against radial perturbations within the probe approximation.

\subsection{Exterior winding and its response}\label{sec:exterior_winding}

The exterior winding is obtained by integrating the three-form $-\operatorname{Tr}(L\wedge L\wedge L)/(24\pi^2)$ over the spatial exterior of the black hole, oriented by $\rnd r\wedge\rnd\theta\wedge\rnd\varphi$. Expressing the current components as $L_i=i\boldsymbol{\tau}\cdot\boldsymbol{\ell}_i$, the Pauli-matrix identity $\operatorname{Tr}(\tau_a\tau_b\tau_c)=2i\epsilon_{abc}$ yields $\operatorname{Tr}(L_rL_\theta L_\varphi)=2\boldsymbol{\ell}_r\cdot
(\boldsymbol{\ell}_\theta\times\boldsymbol{\ell}_\varphi)$. Then, introducing the shorthand $s=\sin F$ and $c=\cos F$, the current components in \eqref{Eq6} yields
\begin{align}
     \boldsymbol{\ell}_\theta\times\boldsymbol{\ell}_\varphi&=(s^2c^2+s^4)\sin\theta\,\mathbf n=s^2\sin\theta\,\mathbf n \qquad \mathrm{and} \qquad \operatorname{Tr}(L_r L_\theta L_\varphi)=2F_r\sin^2F\sin\theta .
\end{align}
Every odd permutation reverses both the triple product and the orientation of the differentials. Thus, all six terms contribute equally, giving $12 F_r\sin^2 F\sin\theta$ as the coefficient of $\rnd r\wedge\rnd\theta\wedge\rnd\varphi$ in the trace. Therefore, using $\int\rnd\Omega=4\pi$ and $F_r\,\rnd r=F'\,\rnd x$ gives
\begin{align}\nonumber
    \rnB&=-\frac{12\cdot4\pi}{24\pi^2}\rnint\sin^2F\,F'=-\frac{1}{\pi}\left[F-\tfrac12\sin(2F)\right]_h^\infty\\
    &=\frac{F_h-\tfrac12\sin(2F_h)}{\pi}.
    \label{rn:B}
\end{align}
The normalization ensures that $\rnB=1$ when $F_h=\pi$ and $F(\infty)=0$. However, since regularity at the event horizon does not constrain $F_h$ to integer multiples of $\pi$, the exterior winding is generally noninteger. As the winding three-form is independent of the spacetime metric, its dependence on the black-hole charge $q$ arises entirely through the chiral field profile.

Introducing the radial winding density $\rho_B(x;q)=-(2/\pi)\sin^2 F\,F'$, its variation with respect to the black-hole charge $q$ is the total radial derivative, namely,
\begin{align}
    \frac{\rnd\rho_B}{\rnd q}=-\frac{2}{\pi}\big[\sin(2F)F'u+\sin^2F\,u'\big]=-\frac{2}{\pi}\big(\sin^2F\,u\big)' .
\end{align}

Integrating the radial winding density from a given radius $x$ to infinity defines the exterior contribution $B_>(x;q)=\int_x^\infty \rho_B(s;q),\rnd s$. Since the asymptotic boundary condition eliminates the contribution at infinity, the charge variation reduces to a boundary term at $x$. Evaluating this expression at the event horizon, $x=h$, also yields the charge dependence of the total exterior winding, so that
\begin{align}
    \frac{\rnd B_{>}(x;q)}{\rnd q}=\frac{2}{\pi}\sin^2 F(x;q)\,u(x;q) \qquad \mathrm{and} \qquad \frac{\rnd\rnB}{\rnd q}=\frac{2}{\pi}\sin^2F_h\,u_h.
    \label{rn:Bq}
\end{align}
This result establishes a direct connection with the energy contained within a given radial shell. At any radius where $u(x;q)=0$, the winding exterior to that radius is stationary under infinitesimal variations of $q$, while the boundary contribution to the charge variation of the interior energy vanishes. Both variations are evaluated at the same prescribed radial coordinate.
\begin{figure}[!ht]
    \centering
    \includegraphics[width=\linewidth]{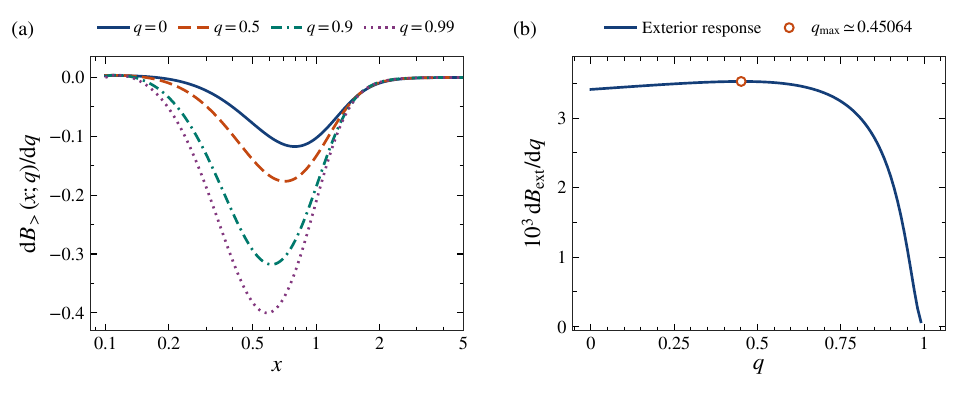}
    \caption{Response of the exterior winding to variations in the black-hole charge $q$ for $h=0.1$. (a) Radial dependence of $\rnd B_>(x;q)/\rnd q$ for selected values of $q$, revealing a substantial redistribution of winding at intermediate radii despite the small net variation over the entire exterior region. (b) Total exterior winding response, $10^3\rnd\rnB/\rnd q$ vs. $q$. The dot indicates the numerically determined maximum at $q\simeq0.45064$.}
    \label{rn:figB}
\end{figure}

Fig. \ref{rn:figB} quantifies the cancellation between the inner and outer regions. At $q=0.50$, the winding outside $x=0.65$ changes at the rate $-0.173765$ per unit $q$. The interval from $h$ to $0.65$ contributes $+0.177288$, leaving $\rnd\rnB/\rnd q=0.003523$. The radial component of the spacetime winding current contains a time derivative of the chiral field and vanishes for each static solution. The change in the exterior winding compares static solutions and does not represent baryon flux through the horizon.

As the charge $q$ increases, the growth of $u_h$ is counterbalanced by the decrease in the factor $(2/\pi)\sin^2 F_h$. The competition between these two contributions produces a shallow maximum of $\rnd\rnB/\rnd q=3.52644\times10^{-3}$ at $q\simeq0.45064$, determined by refining the numerical sampling over the interval $0.30<q<0.60$. At $q=0.99$, although $u_h$ reaches approximately $1.028$, the reduction of the trigonometric weight to $6.96\times10^{-5}$ suppresses the winding response to $\rnd\rnB/\rnd q\simeq7.16\times10^{-5}$.

The trigonometric factor $\sin^2 F$ also determines the deviation of the exterior winding from unity. Introducing $\delta_h=\pi-F_h$, the winding deficit can be expressed as $(2/\pi)\int_0^{\delta_h}\sin^2 t\,\rnd t$. A Taylor expansion of the integrand about $t=0$, i.e., $\sin^2t\simeq t^2-t^4/3+2t^6/45+\mathcal(t^8)$, yields
\begin{align}
 1-\rnB=\frac{\delta_h-\tfrac12\sin(2\delta_h)}{\pi}
   =\frac{2}{3\pi}\delta_h^3-\frac{2}{15\pi}\delta_h^5
    +\frac{4}{315\pi}\delta_h^7+O(\delta_h^9).
 \label{rn:deficit}
\end{align}
Thus, the exterior winding departs from unity at cubic order in the angular deficit $\delta_h$. Evaluating the series in \eqref{rn:deficit} avoids the loss of numerical precision associated with subtracting nearly equal quantities as the winding approaches unity. The asymptotic dependence of $\delta_h$ on $1-q$ is established through the near-horizon.

\begin{figure}[!ht]
    \centering
    \includegraphics[width=\linewidth]{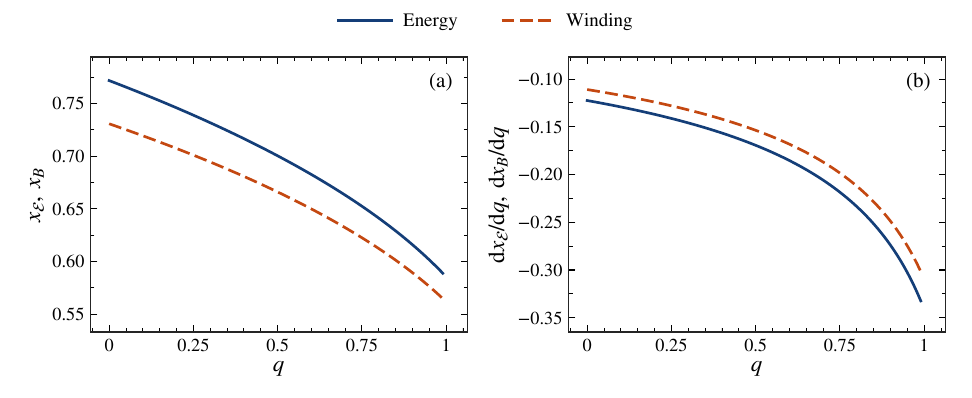}
    \caption{Charge dependence of the characteristic radii of the chiral soliton for $h=0.1$. Figure (a) shows the radii $x_{\mathcal E}$ (solid blue curve) and $x_B$ (dashed orange curve), enclosing half of the exterior Killing energy and winding, respectively. Figure (b) displays their corresponding derivatives with respect to $q$. The negative values of both derivatives indicate that the chiral soliton becomes increasingly compact as the black-hole charge increases.}
    \label{fig6}
\end{figure}

To quantify changes in the spatial extent of the chiral soliton, we introduce the radii $x_{\rnE}$ and $x_B$, within which half of the exterior energy and winding are contained, respectively. For monotonically decreasing profiles, both radial densities are positive throughout the exterior region, ensuring that these radii are uniquely determined by
\begin{align}
    \rnE_{<}(x_{\rnE};q)=\tfrac12\rnE(q) \qquad \mathrm{and} \qquad B_{>}(x_B;q)=\tfrac12\rnB(q).
    \label{116}
\end{align}
Since the radii $x_{\rnE}$ and $x_B$ depend on $q$, differentiating Eq. \eqref{116} requires accounting for both the variations of the radial densities and the displacement of the integration boundaries. The dependence of the upper limit of the energy integral and the lower limit of the winding integral on $q$ introduces the additional terms $K(x_)$, $\rnd x_\rnE/\rnd q$ and $-\rho_B(x_B)\,\rnd x_B/\rnd q$, respectively. Combining these contributions with the charge derivatives given in Eqs. \eqref{Eq50} and \eqref{rn:Bq}, and solving for the corresponding radial variations, we obtain
\begin{align}
    \frac{\rnd x_{\rnE}}{\rnd q}=\frac{\tfrac12\,\rnd\rnE/\rnd q+
   \int_h^{x_{\rnE}}\rnR(s;q)\,\rnd s-(PF'u)(x_{\rnE})}{K(x_{\rnE})},
   \label{rn:medians1}
\end{align}
and
\begin{align}
    \frac{\rnd x_B}{\rnd q}&=\frac{(2/\pi)\sin^2 F(x_B)\,u(x_B)-\tfrac12\,\rnd\rnB/\rnd q}{\rho_B(x_B)}.
    \label{rn:medians2}
\end{align}
The numerical results obtained from Eqs. \eqref{rn:medians1} and \eqref{rn:medians2} for $h=0.1$ are presented in Fig. \ref{fig6}(a) and \ref{fig6}(b). Fig. \ref{fig6}(a) shows the dependence of the characteristic radii $x_\rnE$ and $x_B$ on the black-hole charge $q$, whereas Fig. \ref{fig6}(b) displays their respective derivatives. Both radii decrease monotonically with increasing charge, as confirmed by the negative values of their derivatives throughout the range considered. This behavior reveals a progressive redistribution of the exterior energy and winding toward smaller areal radii, indicating that the chiral soliton becomes more spatially concentrated around the black hole as its charge increases.
Furthermore, one notes that between $q=0$ and $0.99$, $x_{\rnE}$ decreases from $0.77168$ to $0.58887$ and $x_B$ from $0.73068$ to $0.56479$. The corresponding reductions in areal radius are $23.69\%$ and $22.70\%$, although the total exterior winding increases by only $0.31\%$.

\section{Extremal limit and emergence of unit exterior winding}\label{s4}

The analysis in Sec. \ref{s3} shows that increasing the electric charge while preserving the horizon area reduces the exterior Killing energy and concentrates the chiral configuration at smaller areal radii. At the same time, the exterior winding increases towards unity, although its variation with respect to the charge becomes increasingly small near extremality, as illustrated in Fig. \ref{rn:figB}(b). Eq. \eqref{rn:deficit} relates this behaviour to the angular deficit at the event horizon, $\delta_h=\pi-F_h$, but does not determine how rapidly $\delta_h$ vanishes as extremality is approached. The horizon regularity condition derived in Sec. \ref{sec:ends} already indicates that this deficit is linear in $1-q$, provided that the radial derivative of the chiral field admits a finite, nonzero limit. The purpose of this section is to determine the corresponding coefficient by constructing the extremal configuration independently and matching it to the nonextremal solutions in the near-horizon region. Naturally, this procedure establishes a quantitative relation between the geometry of the extremal throat and the approach to unit exterior winding.

\subsection{Regular chiral configurations at extremality}
\label{subs4_regular}

As $q\to 1^{-}$, the two horizons of the Reissner-Nordstr\"om geometry coalesce and the surface gravity tends to zero. At $q=1$, the metric function in Eq. \eqref{Eq4} becomes $N=z^2/(h+z)^2$, where $z=x-h$. Unlike the nonextremal case, the zero of $N$ is now of second order. For a chiral profile that is smooth in ingoing Eddington-Finkelstein coordinates and has a finite radial derivative, one has $NAF'=\mathcal O(z^2)$. Consequently, the horizon limit of Eq.~\eqref{Eq22} yields the algebraic condition $V_F(h,F_h)=0$, as previously established in Eq. \eqref{Eq40}. The same condition follows from Eq. \eqref{Eq28} for a sequence of nonextremal solutions whose horizon derivative $p_h$ remains bounded as $q\to1^-$. Since $1+\sin^2 F_h/h^2$ is strictly positive, the admissible horizon values are $F_h=k\pi/2$, with $k\in\mathbb Z$.

The regularity condition determines the possible horizon values but does not, by itself, establish whether a nonconstant profile can depart smoothly from each of them. To investigate this issue, we consider a local deformation $F=F_*+\lambda\zeta$, where $F_*=k\pi/2$ and $\lambda$ is an infinitesimal parameter. Defining $A_*(x)=A(x,F_*)$, the linearisation of Eq. \eqref{Eq22} gives $(NA_*\zeta')'=V_{FF}(x,F_*)\zeta$. Near the extremal horizon, $NA_*\simeq z^2 A(h,F_*)/h^2$. Substituting $\zeta\propto z^\nu$ into the linearised equation and recalling Eq. \eqref{Eq30}, we obtain
\begin{align}
    \nu(\nu+1)\equiv\frac{h^2 V_{FF}(h,F_*)}{A(h,F_*)}=\begin{cases} 2, & F_*=k\pi,\\[2pt] -\dfrac{2(h^2+1)}{h^2+2}, & F_*=(k+\tfrac12)\pi. \end{cases}
    \label{eq:indicial}
\end{align}
For $F_*=k\pi$, the indicial roots are $\nu=1$ and $\nu=-2$. Regularity selects the solution proportional to $z$, whose amplitude is not determined by the local equation. By contrast, for $F_*=(k+\tfrac12)\pi$, the exponents are $\nu=-\tfrac12\pm\tfrac{i}{2}\sqrt{(7h^2+6)/(h^2+2)}$. Thus, any nonzero linearised departure from these half-integer values exhibits an oscillatory behaviour with an envelope proportional to $z^{-1/2}$, which is incompatible with a regular horizon profile.

Therefore, this distinction admits a geometric interpretation. For instance, the extremal near-horizon geometry is locally $\mathrm{AdS}_2\times S^2$, with both factors having radius $r_+$~\cite{CarrollJohnsonRandall}. Indeed, the quadratic radial action obtained from Eq. \eqref{Eq86} about the constant configuration $F_*$ contains the kinetic contributions $A(h,F_*)[h^2(\partial_{\hat t}\zeta)^2/z^2-z^2(\partial_z\zeta)^2/h^2]/2$, together with the potential contribution $-V_{FF}(h,F_*)\zeta^2/2$, to lowest order in the throat. Therefore, the dimensionless effective mass of this radial scalar is $m_{\mathrm{eff}}^2r_+^2=h^2V_{FF}(h,F_*)/A(h,F_*)$, precisely the quantity appearing on the right-hand side of Eq. \eqref{eq:indicial}. For the half-integer horizon values, it localizes below the $\mathrm{AdS}_2$ Breitenlohner-Freedman bound, $m_{\mathrm{eff}}^2r_+^2\geq-1/4$~\cite{BF}, consistently with the complex radial exponents.

The configurations examined in Sec.~\ref{s3} suggest that the relevant extremal solution has $F_*=\pi$. This choice is also consistent with Eq. \eqref{rn:B}, which implies unit exterior winding when $F_h=\pi$ and $F(\infty)=0$. To construct the corresponding solution, we extend the near-horizon expansion \eqref{eq:indicial} to cubic order, writing $F_{\mathrm{ext}}=\pi+az+bz^2+c_3z^3+\mathcal O(z^4)$, with $a=F'_{\mathrm{ext}}(h)$. Using $NA=z^2[1+2\sin^2F/(h+z)^2]$ in Eq.~\eqref{Eq22}, its two sides become
\begin{align}
    (NAF')'\simeq 2az+6bz^2+\left(12c_3+\frac{8a^3}{h^2}\right)z^3+\mathcal O(z^4)
\end{align}
and
\begin{align}
    \tfrac12 NA_F F'^2+V_F&=2az+2bz^2+\left(2c_3-\frac{4a^3}{3}+\frac{4a^3}{h^2}\right)z^3+\mathcal O(z^4).
    \label{eq:extseries}
\end{align}
Equating the corresponding powers of $z$ recovers $b=0$ and determines the cubic coefficient, $c_3=-a^3[2/15+2/(5h^2)]$. Thus, $a$ remains the only free parameter of the regular near-horizon data at this order, and its admissible value is selected by the asymptotic vacuum condition. The numerical boundary-value problem uses this expansion at $x=h+\epsilon$ and the extremal form of the outer condition \eqref{Eq38}, $F'(R)=-2F(R)/(R-h)$, at a sufficiently large radius $R$. For $h=0.1$ and $\epsilon=2\times10^{-6}$, the resulting extremal configuration has $a=-21.23738$ and $\mathcal E_{\mathrm{ext}}=4.70464422$. Its negative horizon derivative is consistent with the decreasing profiles investigated in Sec. \ref{s3}, whereas Eq. \eqref{rn:B} yields $B_{\mathrm{ext}}=1$.

\subsection{Near-horizon matching and winding-deficit scaling}
\label{sec:matching}

Having obtained the extremal configuration independently, we can now relate its near-horizon derivative to the charge dependence of the nonextremal solutions. This relation requires particular care because the limit $q\to1^{-}$ changes the radial scale in the vicinity of the horizon. For $0<\Delta=h(1-q)\ll h$, Eq. \eqref{Eq4} distinguishes the inner region $z\ll\Delta$, in which the metric function has a simple zero, from the intermediate region $\Delta\ll z\ll h$, in which $N\simeq z^2/h^2$. The geometric difference between these regions is reflected in the proper radial distance from the event horizon to $x=h+Z$, measured on a static spatial slice. For $Z\ll h$, this distance is
\begin{align}
    \ell(Z)=\frac{1}{ef}\int_0^Z\,\frac{h+z}{\sqrt{z(z+\Delta)}}\,\mathrm dz\simeq 2r_+\operatorname{arsinh}\sqrt{\frac{Z}{\Delta}}+\mathcal O\left(\frac{Z}{ef}\right).
    \label{eq:proper}
\end{align}
At a prescribed $Z$, the proper distance grows logarithmically as $\Delta\to0^{+}$, reflecting the development of the extremal throat. Although its extent in proper distance increases, the corresponding variation of the chiral field can be treated analytically wherever its departure from $\pi$ remains small.

To describe this departure, define $w(x;q)=F(x;q)-\pi$. In the linear approximation, $A=x^2$ and $V_F=2w$, so that $w$ obeys the same equation as the asymptotic perturbation in Eq. \eqref{Eq31}, namely $[z(z+\Delta)w']'=2w$. As discussed in Eqs.~\eqref{Eq32}-\eqref{Eq34}, the general solution is a linear combination of the Legendre functions $P_1(y)=y$ and $Q_1(y)$, with $y=1+2z/\Delta$. However, unlike the asymptotic vacuum analysis in Sec.~\ref{sec:ends}, regularity at the event horizon now excludes $Q_1$, which diverges logarithmically as $y\to1^+$. Therefore, the regular inner solution is
\begin{align}
    w(z;q)=w_h(q)\left(1+\frac{2z}{\Delta}\right),
    \label{eq:throat}
\end{align}
at linear order in $w$ where $w_h=F_h-\pi$.

For a family of configurations that approaches the smooth extremal profile $F_{\mathrm{ext}}=\pi+az+\mathcal O(z^3)$, the two descriptions must agree in the overlap region $\Delta\ll z\ll h$, with $|a|z\ll\min(1,h)$. In this region, the dominant radial contribution in Eq. \eqref{eq:throat} is $2w_h z/\Delta$, while the extremal departure is $az$. Matching their coefficients gives $w_h=a\Delta/2+o(\Delta)$. In terms of the angular deficit introduced in Sec. \ref{sec:exterior_winding}, we find
\begin{align}
    \delta_h=\pi-F_h\simeq -\frac{ah}{2}(1-q)+o(1-q).
    \label{eq:anglelaw}
\end{align}
This result agrees with Eq. \eqref{e44} and identifies the limiting nonextremal horizon derivative with that of the independently constructed extremal profile, provided that the smooth matching assumption holds.

The significance of this relation becomes apparent upon recalling the winding expansion in Eq. \eqref{rn:deficit}. Whereas the angular deficit vanishes linearly in $1-q$, the exterior winding differs from unity first at cubic order in $\delta_h$. Combining Eq. \eqref{eq:anglelaw} with Eq. \eqref{rn:deficit}, one obtains that
\begin{align}
    1-B_{\mathrm{ext}}\simeq \frac{(-a)^3h^3}{12\pi}(1-q)^3+o\left((1-q)^3\right).
    \label{eq:scaling}
\end{align}
The cubic power in this expression has two distinct origins, viz., the near-horizon matching determines the linear angular deficit, whereas the factor $\sin^2F$ in the winding density suppresses the change in winding near $F=\pi$. Furthermore, Eq. \eqref{Eq2} implies $1-q=4\pi r_+T_H$. Since $r_+$ is kept constant throughout the charge variation, Eq. \eqref{eq:scaling} also implies $1-B_{\mathrm{ext}}\propto T_H^3$ as $T_H\to0$.
\begin{figure}[!ht]
    \centering
    \includegraphics[width=\linewidth]{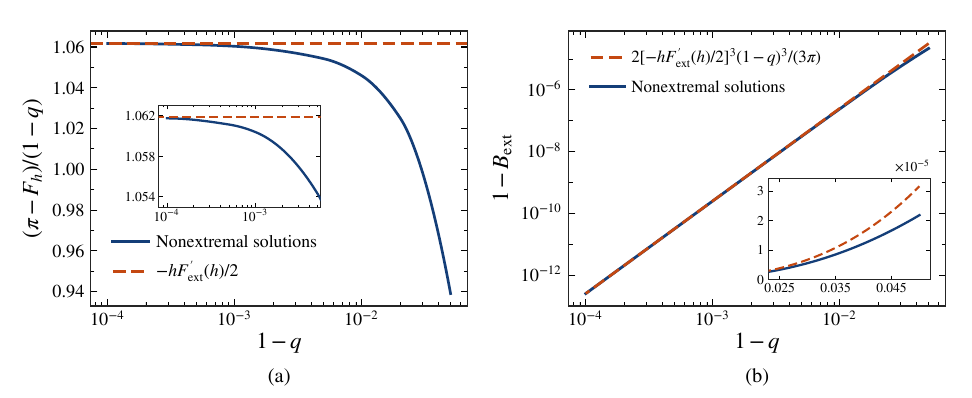}
    \caption{Approach to extremality at $h=0.1$. (a) Normalised angular deficit $(\pi-F_h)/(1-q)$, compared with the limiting value $-hF'_{\mathrm{ext}}(h)/2$ given by Eq. \eqref{eq:anglelaw}. (b) Exterior winding deficit vs. $1-q$ on logarithmic axes, compared with the cubic prediction in Eq. \eqref{eq:scaling}. The numerical data are obtained from the nonextremal boundary-value problem, whereas the dashed curves use the independently computed extremal solution. The insets resolve selected intervals in $1-q$.}
    \label{fig:scaling}
\end{figure}

For the extremal configuration at $h=0.1$, the independently computed value of $a$ predicts $-ah/2=1.061869$ for the coefficient of the angular deficit and $(-a)^3h^3/(12\pi)=0.254081$ for the cubic winding coefficient. Fig. \ref{fig:scaling} compares these predictions with the results obtained from the nonextremal boundary-value problem. In Fig. \ref{fig:scaling}(a), the ratio $(\pi-F_h)/(1-q)$ approaches the value determined from the extremal profile. Fig. \ref{fig:scaling}(b) shows that the winding deficit follows the cubic scaling in Eq. \eqref{eq:scaling}, with the coefficient determined by the same near-horizon derivative. More specifically, at $q=0.9999$, the nonextremal solution gives $F'_h=-21.23428$, $(\pi-F_h)/(1-q)=1.061715$ and
$(1-B_{\mathrm{ext}})/(1-q)^3=0.253970$. The winding deficit is evaluated using Eq. \eqref{rn:deficit} to avoid the loss of numerical precision associated with subtracting nearly equal quantities.
%The approach to the extremal configuration is also reflected in the energy response introduced in Sec. \ref{s3.1}. Evaluating the density $\mathcal R$ defined in Eq. \eqref{Eq45} on the extremal solution gives $\int_h^\infty\mathcal R\,\mathrm dx=0.68555905$, compared with $0.68550437$ for the nonextremal solution at $q=0.9999$. Moreover, the finite horizon derivative implies $\mathcal R=ha^2z/2+\mathcal O(z^2)$ on the extremal profile, in agreement with the near-horizon behaviour established in Eq. \eqref{Eq46}. Thus, the increasing proper distance associated with the extremal throat does not induce a singularity in the explicit metric contribution to the energy response. 

%Furthermore, for the decreasing family studied at $h=0.1$, unit exterior winding is approached through the regular inner solution rather than imposed as a boundary condition on every nonextremal configuration. This conclusion is conditional on the existence of a smooth extremal limit and pertains to the probe approximation adopted throughout the analysis.

\section{Conclusions}\label{s5}

In this work, we have investigated how the electric charge of a Reissner–Nordstr\"om black hole influences the physical properties of electrically neutral chiral solitons. By considering configurations with the same horizon area and neglecting the gravitational back-reaction effect of the chiral field, we have shown that the geometry alone can produce significant changes in the energy, spatial structure, and topological properties of these configurations.

One of our main findings is that the exterior Killing energy decreases monotonically as the black-hole charge increases. This behaviour follows analytically from the variational properties of the energy functional and the explicit dependence of the metric on the electric charge. Interestingly, the reduction in the total energy is accompanied by a local enhancement of the energy density over certain radial intervals. This apparent contrast arises from the adjustment of the chiral field to the underlying geometry, which favours the concentration of energy at smaller areal radii. Moreover, the relationship between the curvature of the Killing energy and the second variation of the energy functional provides a physical understanding of why the energy reduction becomes more pronounced as the black hole approaches extremality.

The investigation of radial perturbations reveals that the modifications induced by the electric charge do not compromise the linear stability of the configurations examined. Although increasing the charge deepens the effective potential well and reduces the height of its inner barrier, our numerical analysis provides no evidence of exponentially growing radial modes. Nevertheless, the charge has a substantial influence on the transmission of radial waves, with its effects depending on the oscillation frequency. These results illustrate how the background geometry can modify the propagation of chiral perturbations without inducing radial instabilities within the regime considered.

Another interesting aspect concerns the spatial distribution of the exterior baryon number. As the electric charge increases, both the energy and winding become concentrated at smaller areal radii. The characteristic radii associated with these quantities decrease by approximately $24\%$ and $23\%$, respectively, over the investigated charge interval, whereas the total exterior baryon number increases by only $0.31\%$. This difference reveals that the spatial structure of the chiral soliton is considerably more sensitive to changes in the black-hole charge than its total exterior winding.

The approach to extremality is particularly revealing. The emergence of an extended near-horizon throat modifies the regularity conditions governing the chiral field and allows the recovery of unit exterior baryon number. Through a near-horizon matching analysis, supported by the independent numerical construction of the extremal configuration, we have established that the exterior winding deficit vanishes cubically with the Hawking temperature. The origin of this behaviour lies in the interplay between the near-horizon geometry and the nonlinear character of the chiral winding density. This result establishes a connection between the near-extremal behaviour of the spacetime and the topological properties of the surrounding matter configuration.

Overall, our findings reveal that black-hole charge can play a significant role in determining the structure of topological matter, even when the matter field is electrically neutral.

\section*{Acknowledgment}

This work was supported in part by the São Paulo Research Foundation (FAPESP) through the grant 2025/05176-7 (F. C. E. Lima), and by the National Council for Scientific and Technological Development (CNPq) with grant 151845/2025-5 (F. M. Belchior).

\section*{Conflicts of interest}

The authors declare that they have no competing interests.

\bibliographystyle{unsrt}
\bibliography{references}

@article{Skyrme,
  author        = {Skyrme, T. H. R.},
  title         = {{A non-linear field theory}},
  journal       = {Proc. R. Soc. Lond. A},
  volume        = {260},
  number        = {1300},
  pages         = {127--138},
  year          = {1961},
  doi           = {10.1098/rspa.1961.0018}
}

@article{SkyrmeB,
  author        = {Skyrme, T. H. R.},
  title         = {{A unified field theory of mesons and baryons}},
  journal       = {Nucl. Phys.},
  volume        = {31},
  pages         = {556--569},
  year          = {1962},
  doi           = {10.1016/0029-5582(62)90775-7}
}

@article{LM,
  author        = {Luckock, H. and Moss, I.},
  title         = {{Black holes have skyrmion hair}},
  journal       = {Phys. Lett. B},
  volume        = {176},
  number        = {3--4},
  pages         = {341--345},
  year          = {1986},
  doi           = {10.1016/0370-2693(86)90175-9}
}

@article{HPRS,
  author        = {Herdeiro, C. A. R. and Perapechka, I. and Radu, E. and Shnir, Y.},
  title         = {{Skyrmions around Kerr black holes and spinning BHs with Skyrme hair}},
  journal       = {JHEP},
  volume        = {2018},
  number        = {10},
  pages         = {119},
  year          = {2018},
  doi           = {10.1007/JHEP10(2018)119},
  eprint        = {1808.05388},
  archivePrefix = {arXiv},
  primaryClass  = {gr-qc},
  ids           = {Herdeiro2018}
}

@article{PS,
  author        = {Perapechka, I. and Shnir, Y.},
  title         = {{Generalized Skyrmions and hairy black holes in asymptotically $\mathrm{AdS}_4$ spacetime}},
  journal       = {Phys. Rev. D},
  volume        = {95},
  number        = {2},
  pages         = {025024},
  year          = {2017},
  doi           = {10.1103/PhysRevD.95.025024},
  eprint        = {1612.01914},
  archivePrefix = {arXiv},
  primaryClass  = {hep-th}
}

@article{GN,
  author        = {Gudnason, S. B. and Nitta, M.},
  title         = {{Higher-order Skyrme hair of black holes}},
  journal       = {JHEP},
  volume        = {2018},
  number        = {05},
  pages         = {071},
  year          = {2018},
  doi           = {10.1007/JHEP05(2018)071},
  eprint        = {1803.10786},
  archivePrefix = {arXiv},
  primaryClass  = {hep-th}
}

@article{MSW,
  author        = {Moss, Ian G. and Shiiki, Noriko and Winstanley, Elizabeth},
  title         = {{Monopole black hole skyrmions}},
  journal       = {Class. Quantum Grav.},
  volume        = {17},
  number        = {20},
  pages         = {4161--4174},
  year          = {2000},
  doi           = {10.1088/0264-9381/17/20/301},
  eprint        = {gr-qc/0005007},
  archivePrefix = {arXiv}
}

@article{CarrollJohnsonRandall,
  author        = {Carroll, S. M. and Johnson, M. C. and Randall, L.},
  title         = {{Extremal limits and black hole entropy}},
  journal       = {JHEP},
  volume        = {2009},
  number        = {11},
  pages         = {109},
  year          = {2009},
  doi           = {10.1088/1126-6708/2009/11/109},
  eprint        = {0901.0931},
  archivePrefix = {arXiv},
  primaryClass  = {hep-th}
}

@article{BF,
  author        = {Breitenlohner, P. and Freedman, D. Z.},
  title         = {{Stability in gauged extended supergravity}},
  journal       = {Ann. Phys. (N.Y.)},
  volume        = {144},
  pages         = {249--281},
  year          = {1982},
  doi           = {10.1016/0003-4916(82)90116-6}
}

@article{Reissner1916,
  author        = {Reissner, H.},
  title         = {{{\"U}ber die Eigengravitation des elektrischen Feldes nach der Einsteinschen Theorie}},
  journal       = {Ann. Phys. (Berlin)},
  volume        = {355},
  number        = {9},
  pages         = {106--120},
  year          = {1916},
  doi           = {10.1002/andp.19163550905}
}

@article{Nordstrom1918,
  author        = {Nordstr{\"o}m, G.},
  title         = {{On the energy of the gravitation field in Einstein's theory}},
  journal       = {Proc. K. Ned. Akad. Wet.},
  volume        = {20},
  number        = {2},
  pages         = {1238--1245},
  year          = {1918},
  url           = {https://dwc.knaw.nl/DL/publications/PU00012316.pdf}
}

@article{elgood2020,
  author        = {Elgood, Z. and Meessen, P. and Ort{\'i}n, T.},
  title         = {{The first law of black hole mechanics in the Einstein--Maxwell theory revisited}},
  journal       = {JHEP},
  volume        = {2020},
  number        = {09},
  pages         = {026},
  year          = {2020},
  doi           = {10.1007/JHEP09(2020)026},
  eprint        = {2006.02792},
  archivePrefix = {arXiv},
  primaryClass  = {hep-th}
}

@article{Hawking1975,
  author        = {Hawking, S. W.},
  title         = {{Particle creation by black holes}},
  journal       = {Commun. Math. Phys.},
  volume        = {43},
  number        = {3},
  pages         = {199--220},
  year          = {1975},
  doi           = {10.1007/BF02345020}
}

@article{Bardeen1973,
  author        = {Bardeen, J. M. and Carter, B. and Hawking, S. W.},
  title         = {{The four laws of black hole mechanics}},
  journal       = {Commun. Math. Phys.},
  volume        = {31},
  number        = {2},
  pages         = {161--170},
  year          = {1973},
  doi           = {10.1007/BF01645742}
}

@article{Gibbons1977,
  author        = {Gibbons, G. W. and Hawking, S. W.},
  title         = {{Action integrals and partition functions in quantum gravity}},
  journal       = {Phys. Rev. D},
  volume        = {15},
  number        = {10},
  pages         = {2752--2756},
  year          = {1977},
  doi           = {10.1103/PhysRevD.15.2752}
}

@article{Wald2001,
  author        = {Wald, R. M.},
  title         = {{The thermodynamics of black holes}},
  journal       = {Living Rev. Relativ.},
  volume        = {4},
  pages         = {6},
  year          = {2001},
  doi           = {10.12942/lrr-2001-6},
  eprint        = {gr-qc/9912119},
  archivePrefix = {arXiv}
}

@article{vera2025,
  author        = {Vera, A.},
  title         = {{Universal self-gravitating skyrmions}},
  journal       = {JHEP},
  volume        = {2025},
  number        = {10},
  pages         = {119},
  year          = {2025},
  doi           = {10.1007/JHEP10(2025)119},
  eprint        = {2503.03872},
  archivePrefix = {arXiv},
  primaryClass  = {hep-th}
}

@article{manton2024,
  author        = {Manton, N. S.},
  title         = {{Robustness of the hedgehog Skyrmion}},
  journal       = {JHEP},
  volume        = {2024},
  number        = {08},
  pages         = {015},
  year          = {2024},
  doi           = {10.1007/JHEP08(2024)015},
  eprint        = {2405.05731},
  archivePrefix = {arXiv},
  primaryClass  = {hep-th}
}

@article{speight2008,
  author        = {Speight, J. M.},
  title         = {{A pure Skyrme instanton}},
  journal       = {Phys. Lett. B},
  volume        = {659},
  number        = {1--2},
  pages         = {429--433},
  year          = {2008},
  doi           = {10.1016/j.physletb.2007.10.040},
  eprint        = {hep-th/0703198},
  archivePrefix = {arXiv}
}

@article{Shnir2020,
  author        = {Shnir, Y.},
  title         = {{Black holes with Skyrmion-anti-Skyrmion hairs}},
  journal       = {Phys. Lett. B},
  volume        = {810},
  pages         = {135847},
  year          = {2020},
  doi           = {10.1016/j.physletb.2020.135847},
  eprint        = {2008.09452},
  archivePrefix = {arXiv},
  primaryClass  = {hep-th}
}

@article{Dzhunushaliev2025,
  author        = {Dzhunushaliev, V. and Folomeev, V. and Kunz, J. and Shnir, Y.},
  title         = {{Gravitating Skyrmions with localized fermions}},
  journal       = {Eur. Phys. J. C},
  volume        = {85},
  number        = {4},
  pages         = {391},
  year          = {2025},
  doi           = {10.1140/epjc/s10052-025-14074-4},
  eprint        = {2407.17504},
  archivePrefix = {arXiv},
  primaryClass  = {hep-th}
}

@article{HenriquezBaez2025,
  author        = {Henr{\'i}quez-Baez, C. and Lagos, M. and Rodr{\'i}guez, E. and Vera, A.},
  title         = {{Exact charged and rotating toroidal black hole in the $SU(N)$ Einstein-Skyrme model}},
  journal       = {Phys. Rev. D},
  volume        = {111},
  number        = {10},
  pages         = {104016},
  year          = {2025},
  doi           = {10.1103/PhysRevD.111.104016},
  eprint        = {2412.12343},
  archivePrefix = {arXiv},
  primaryClass  = {hep-th},
  ids           = {henriquez2025}
}

@article{Kirichenkov2024,
  author        = {Kirichenkov, R. and Kunz, J. and Sawado, Nobuyuki and Shnir, Y.},
  title         = {{Skyrmions and pion stars in the gauged $U(1)$ Einstein--Skyrme model}},
  journal       = {Phys. Rev. D},
  volume        = {109},
  number        = {4},
  pages         = {045002},
  year          = {2024},
  doi           = {10.1103/PhysRevD.109.045002},
  eprint        = {2311.12432},
  archivePrefix = {arXiv},
  primaryClass  = {hep-th}
}

@article{Canfora2013,
  author        = {Canfora, F. and Maeda, H.},
  title         = {{Hedgehog ansatz and its generalization for self-gravitating Skyrmions}},
  journal       = {Phys. Rev. D},
  volume        = {87},
  number        = {8},
  pages         = {084049},
  year          = {2013},
  doi           = {10.1103/PhysRevD.87.084049},
  eprint        = {1302.3232},
  archivePrefix = {arXiv},
  primaryClass  = {gr-qc}
}

@article{francaviglia2005,
  author        = {Francaviglia, M. and Palese, M. and Vitolo, R.},
  title         = {{The Hessian and Jacobi morphisms for higher order calculus of variations}},
  journal       = {Differ. Geom. Appl.},
  volume        = {22},
  number        = {1},
  pages         = {105--120},
  year          = {2005},
  doi           = {10.1016/j.difgeo.2004.07.008},
  eprint        = {math-ph/0311022},
  archivePrefix = {arXiv}
}

@article{Ghosh2018,
  author        = {Ghosh, A. and Mishra, R.},
  title         = {{Inhomogeneous Jacobi equation for minimal surfaces and perturbative change in holographic entanglement entropy}},
  journal       = {Phys. Rev. D},
  volume        = {97},
  number        = {8},
  pages         = {086012},
  year          = {2018},
  doi           = {10.1103/PhysRevD.97.086012},
  eprint        = {1710.02088},
  archivePrefix = {arXiv},
  primaryClass  = {hep-th}
}

@book{Manton2022Nuclei,
  author = {Manton, N. S.},
  title = {Skyrmions: A Theory of Nuclei},
  publisher = {World Scientific},
  year = {2022},
  doi = {10.1142/q0368},
  isbn = {9781800612471}
}

@article{Ipinza2021gravitating,
  title={Gravitating Meron-like topological solitons in massive Yang-Mills theory and the Einstein-Skyrme model},
  author={Ipinza, M. and Salgado-Rebolledo, P.},
  journal={Eur. Phys. J. C},
  volume={81},
  number={7},
  pages={654},
  year={2021},
  publisher={Springer}
}

@article{khodaei2019,
  title={No skyrmion hair for stationary spherically symmetric reflecting stars},
  author={Khodaei, M. and Sadjadi, H. M.},
  journal={Phys. Lett. B},
  volume={797},
  pages={134922},
  year={2019},
  publisher={Elsevier}
}

\end{document}